\documentclass[sn-mathphys-num]{sn-jnl}
\usepackage{graphicx}
\usepackage{multirow}
\usepackage{amsmath,amssymb,amsfonts}%
\usepackage{amsthm}
\usepackage{mathrsfs}
\usepackage[title]{appendix}
\usepackage{xcolor}
\usepackage{textcomp}
\usepackage{manyfoot}
\usepackage{booktabs}
\usepackage{algorithm}
\usepackage{algorithmicx}
\usepackage{algpseudocode}
\usepackage{listings}
\usepackage{subcaption}
\usepackage{threeparttable}
\usepackage{csquotes}
\usepackage{nicematrix}
\usepackage{lmodern}
\usepackage{mathrsfs}
\usepackage{mathtools}
\usepackage{anyfontsize}
\usepackage{tikz}
\usetikzlibrary{shapes.geometric, arrows.meta, positioning, calc}
\usepackage{float}
\usepackage{placeins}
\usepackage{tabularx}

\newtheoremstyle{upright}
  {\topsep}{\topsep}   
  {\normalfont}        
  {}                   
  {\bfseries}          
  {.}                 
  {.5em}             
  {}
  
\theoremstyle{upright}
\newtheorem{theorem}{Theorem}
\newtheorem{property}{Property}

\newtheorem{proposition}{Proposition}
\newtheorem{definition}{Definition}

\begin{document}

\title[Article Title]{Quantification of joint and conditional dependence of surface soil moisture on atmospheric stress}
	
 \author[1]{\fnm{Sachini} \sur{Karunarathne}}
 \author[2]{\fnm{Sanjeewa} \sur{Perera}}
\author*[3]{\fnm{Kushani} \sur{De Silva}}\email{kushanipdesilva@gmail.com, sarachchilag@lamar.edu}

\affil[1,2]{\orgdiv{ Centre for Mathematical Modeling, Department of Mathematics}, \orgname{University of Colombo}, \orgaddress{\city{Colombo 0003}, \country{Sri Lanka}}}
\affil[1]{\orgdiv{Department of Mathematics}, \orgname{University of Ruhuna}, \orgaddress{\city{Matara}, \country{Sri Lanka}}}
\affil[3]{\orgdiv{Department of Mathematics}, \orgname{Lamar University}, \orgaddress{\city{Beaumont}, \country{TX 77710, USA}}}

\abstract{Environmental indices are widely used to characterize and monitor the occurrence and evolution of extreme events over time. Traditionally, these indices are constructed by transforming one or more observed variables onto a common scale, relying on historical observations collected over an extended period. Although threshold-based indices provide an effective means of identifying and monitoring extreme conditions, their predictive capabilities are often constrained by their dependence on observed data. This study introduces a dependency-based index framework that offers an alternative perspective by characterizing the variable of interest through its probabilistic dependencies on an associated observable system. Rather than constructing an index solely from historical observations of the target variable, the proposed approach establishes a dependence structure between two interconnected systems, allowing information from one system to infer the behavior of the other. Specifically, we investigate soil moisture as a dependent system driven by atmospheric conditions, establishing probabilistic relationships between atmospheric variables and soil moisture. By leveraging these relationships, the framework provides a means of assessing and anticipating soil moisture conditions using observed and forecasted atmospheric information. The proposed framework offers a potential pathway for understanding environmental hazards, including droughts, floods, and landslides, through the characterization of dependencies between interconnected environmental systems.}
\keywords{Droughts, Atmosphere, Conditional Dependence, Conditional probability, Copula}
	
\maketitle
	
\section{Introduction}\label{section1}

A single combined index provides a probability-based framework for representing complex, potentially multidimensional systems on a common measurement scale, enabling systematic interpretation, comparison, and monitoring of system phenomena while accounting for underlying uncertainty and variability. Such indices allow high-dimensional systems, especially environmental processes to be summarized into a tractable form while still retaining the essential dynamics necessary for monitoring and forecasting. In the context of drought monitoring, a range of drought indices has been developed to characterize different dimensions of drought using individual or multiple environmental variables. The Palmer Drought Severity Index (PDSI, \citep{palmer1965meteorological}) uses precipitation, temperature, evaporation, and soil water holding capacity to monitor drought severity. In contrast, the Standardized Precipitation Index (SPI; \citep{Mckee_1993}) provides a relatively simple measure of meteorological drought based solely on precipitation. Soil moisture-based indices provide an alternative perspective by directly characterizing moisture conditions in the soil. Two such approaches are the Standardized Soil Moisture Index (SSI; \citep{sanchez_2025}) and the Empirical Standardized Soil Moisture Index (ESSMI; \citep{carrao2016empirical}). Although both indices rely on soil moisture information, they differ in their underlying data sources: SSI uses recalculated soil moisture data derived from remote sensing, whereas ESSMI is constructed using direct surface soil moisture observations. The Multivariate Standardized Drought Index (MSDI; \citep{Hao_2013}) extends this approach by combining SPI and SSI, thereby incorporating information from both precipitation and soil moisture. Other multivariate approaches incorporate additional environmental variables to capture different aspects of drought development. The Combined Flood and Drought Index (CFDI; \citep{Ji_2025}), for instance, incorporates soil moisture, precipitation, and runoff to characterize flash drought conditions. Similarly, \citep{karunarathne_2024} proposed an extension of SPI by incorporating ground temperature data to develop a multivariate drought index that accounts for the joint behavior of precipitation and temperature. Their approach also considers drought intensity and duration in characterizing drought severity. \\

Despite the development of numerous drought indices, accurately characterizing drought remains challenging because of its complex nature and the interactions among environmental variables. Drought can be defined in different ways depending on the system being considered and the impacts of interest, including agricultural production, water resources, and socioeconomic activities. In this study, drought is considered as a prolonged deficiency in soil moisture \citep{AMS59}. The duration of such conditions can vary considerably, ranging from a few months to several years, depending on the environmental conditions and the system under consideration. These variations, together with the potentially nonlinear dependence among climatic and land-surface variables, particularly under extreme conditions, introduce additional challenges for statistical characterization and drought risk assessment. Although existing indices provide valuable tools for monitoring different aspects of drought, representing the joint behavior of multiple environmental variables within a unified probabilistic framework remains an important challenge. In particular, the dependence structure among precipitation, temperature, and soil moisture may become more pronounced or change under extreme conditions. Consequently, approaches that adequately account for these dependencies and their associated uncertainties are needed to improve the characterization of prolonged soil moisture deficits.\\

Among the variables used to characterize drought conditions, soil moisture defines the {intensity} of dry spells experienced by the soil layers and therefore serves as a key indicator of agricultural droughts. Because soil moisture regulates plant water availability, as well as health of roots, prolonged deficits can significantly affect crop productivity and agricultural sustainability \citep{wu_2018, bhattacharya_2021}. Furthermore, soil moisture levels vary with depth, and different soil layers influence plants' water uptake differently. Surface soil moisture (0-5 cm) \citep{NASApower} responds immediately ($\Delta t \to 0$) to rainfall and temperature variability since it constitutes the first layer of interaction with atmospheric stress. In contrast, deeper soil layers generally take longer propagation periods ($\Delta t>0$) to respond and such propagation must be investigated to determine the moisture deficiency impact on crops. Quantifying the dynamics of moisture over time across layers of soil, is therefore requires careful consideration of decreasing time-dependent model and soil type. We identify this as a limitation of our study and recommend it for future work. Thus our work is restricted to surface soil moisture, which serves as an indicator of near-surface hydrological conditions rather than a direct representation of moisture availability throughout the entire soil profile. This is particularly relevant for paddy cultivation (50-100 cm), since paddy root systems are largely concentrated in the upper soil layers, limiting the crop's ability to access water from deeper soil layers during dry periods \citep{allen1998fao}.
Therefore, examining surface soil moisture provides timely information on the onset and development of agricultural droughts. \\

  Hence, soil moisture-based drought indices provide an important link between atmospheric conditions and their impacts on agricultural systems. Several studies have developed such indices by incorporating agricultural variables associated with land–water systems \citep{berg_2018, sheffield_2004, sheffield_2008}. However, these approaches primarily emphasize the agricultural impacts of moisture deficits, with less attention to the underlying soil moisture dynamics and their dependence on atmospheric conditions. Soil moisture represents not only a land-surface variable but also an integrated response of the terrestrial system to atmospheric stresses. Recognizing this connection, and building on previous studies of atmospheric variability and hydrological processes \citep{kumar_2006, feng_2015, li2009impacts, peters_2021}, we distinguish the atmospheric and terrestrial components of the drought system. Specifically, we use rainfall and temperature to characterize atmospheric stress and soil moisture to represent the terrestrial response, thereby accounting for the combined influence of land characteristics and hydrological processes. Accordingly, we develop a framework for inferring soil moisture drought conditions through its statistical dependence on atmospheric stress variables. To the best of our knowledge, a systematic framework explicitly integrating these dependencies in soil moisture index construction has received limited attention. The proposed index primarily characterizes meteorological drought through surface soil moisture information \citep{sheffield_2004}, while providing a foundation for future agricultural drought modeling through the incorporation of root-zone moisture dynamics.\\

In this work, we establish a systematic link between atmospheric stresses and soil moisture by modeling their high-dimensional dependence structures within a predictive framework. Specifically, we develop an index that integrates atmospheric drivers with soil moisture dynamics to capture the mechanisms through which atmospheric conditions influence the development and persistence of dry spells on soil. Unlike existing soil moisture indices that primarily focus on land-surface responses, the proposed approach explicitly incorporates atmospheric forcing, thereby enabling a more comprehensive representation of drought processes. Vine copulas became popular in combining dependence structures between multiple variables \citep{Joe_2014,Aas_2009}. However, the sequence approach used to build the conditional dependencies cannot be used to model the simultaneous dependence of atmospheric stress on a single variable. Our model differs from existing models for constructing soil moisture indices in two ways: (a) it includes atmospheric variables that directly explain dry spells in the soil, rather than relying on land-surface responses, and (b) it links soil moisture to atmospheric conditions through a copula-based dependence structure that is preserved in forecast atmospheric and soil moisture data. This allows the index to be applied to future periods using forecast information. The resulting index characterizes the dependence structure between atmospheric conditions and soil moisture and provides a means of inferring drought conditions through soil moisture under varying atmospheric conditions. The atmosphere and the terrestrial surface represent two distinct yet interconnected ecosystems. In this framework we link these two ecosystems by integrating information from both domains. In particular, we consider rainfall and temperature as the primary atmospheric drivers that create atmospheric force on soil contributing to drought conditions. By integrating these variables into our model, we were able to develop a model that can more accurately measure dry spells on soil. This conditional probabilistic approach not only estimates the model parameters under drought conditions but also captures the complex dependencies.\\
	
This paper is organized as follows: Section \ref{section2} presents the methodology for the conceptual development of the new drought monitoring index, while Section \ref{section3} presents the results and the discussion of its application. Finally, Section \ref{section4} provides the concluding summary with important future directions.

\section{Methodology} \label{section2}

The atmospheric stress associated with an agricultural drought is assumed to be determined by the events of temperature ($T$) and rainfall ($R$). In \cite{condra1944drought}, the atmospheric drought is defined by low precipitation, high temperatures, wind, and low humidity. However, in Sri Lanka being a tropical country, we assume wind levels does not change significantly across zones.  On the other hand, the humidity at $2$ meters is defined as the ratio of vapor pressure to the saturation vapor pressure with respect to a plane surface of pure water, expressed in percent \citep{NASApower}. Therefore, we further assume humidity levels are dependent on temperature and precipitation levels. With that, our study is considering only two major atmospheric variables for simplicity. Let $W = \{R= r, T= t\} \in \mathbb{R}^2$ denote the atmospheric stress over a certain observation window. As a consequence, the resulting moisture levels of the surface soil $x \subseteq X, x \in \mathbb{R}$ is quantified. Therefore, the objective is to infer the dry spells on soil, when drought-related events $W$ are observed:
\begin{equation}
    p\left(\text{soil moisture} \mid \text{atmospheric stress}\right).
    \label{eq:cond_in_words}
\end{equation}

In the following subsections, we first describe the dependence structure and the conditional probability linking atmospheric stress to soil moisture. We then explain how the copula parameters are estimated and how the index is constructed from the estimated parameters.

\subsection{Dependence Structure}\label{2.1}	
When the number of variables exceed two, the dependence is determined by vine structures, and depending on them, specifically the root node, the resulting copula values will be different. Therefore a careful attention must be paid in choosing the vine structure (see Def. \ref{def:dep struct}).
\vspace{5mm}

\begin{definition}[Dependence Structure] \label{def:dep struct}
A dependence structure $\mathcal{D}$ is the ordering of variables
in a vine structure that determines the network of pairwise and
conditional dependence relationships.
\end{definition}
\vspace{5mm}

In our system, there are three variables. However, $x$ is depending on $W$, and thus according to D-vine theory in \cite{bedford_2002}, there are only two possibilities to choose root node from (see Fig. \ref{fig:vine_comparison}). Both structures are valid representations of the joint dependence among the three-variable conditional system, and there is no basis for preference, as there is no evidence to prioritize one stressor over the other. In this work, we adopted the network with root node as $T$ (Fig. \ref{fig:vine_comparison} right panel). Note that, if the root node is changed then the dependence structure $\mathcal{D}$ will be different. This will result in a different index construction when model system $\mathcal{M}$ and data are kept fixed (see Def. \ref{def:dep struct}, Theorem \ref{thm: uniqueness}).\\

\newcommand{\vinediagram}[3]{%
\begin{tikzpicture}[scale=0.6, transform shape, >=Latex,
    vnode/.style={ellipse, draw, minimum width=1.6cm, minimum height=1.1cm}]
    \node[vnode] (A) {#1};
    \node[vnode, right=1.5cm of A] (B) {#2};
    \node[vnode, right=1.5cm of B] (C) {#3};
    \draw (A) -- (B) node[pos=0.3, below=2pt] (l1) {$C_{#1#2}$};
    \draw (B) -- (C) node[pos=0.3, below=2pt] (l2) {$C_{#2#3}$};
    \draw (l1.south) -- ++(0,-0.7) coordinate (p) -| (l2.south);
    \node[below=3pt] at ($(p)!0.5!(p -| l2.south)$) {$C_{#1#3|#2}$};
\end{tikzpicture}}

\begin{figure}[htbp]
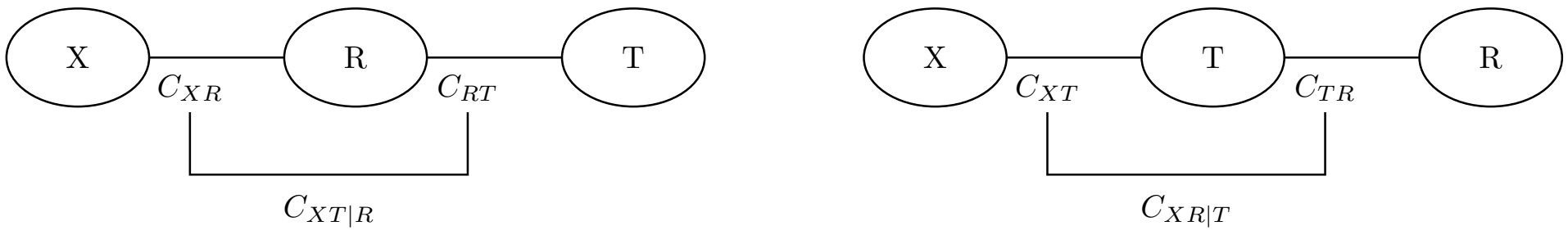

    \centering
    \begin{minipage}{0.45\textwidth}
        \centering
        \scalebox{1.2}{\vinediagram{X}{R}{T}}
    \end{minipage}
    \hspace{0.8cm}
    \begin{minipage}{0.45\textwidth}
        \centering
        \scalebox{1.2}{\vinediagram{X}{T}{R}}
    \end{minipage}

    \caption{D-vine structures for a system of three variables $X$, $R$ and $T$, where the root node can be either $R$ (left) or $T$ (right).}
    \label{fig:vine_comparison}
\end{figure}

\subsection{Model System}

In this work, drought is conceptualized as the impact on soil measured as moisture deficiency caused by atmospheric stress. Thus we model the joint dependencies to capture any extreme dependencies between variables using Sklar's theorem \citep{Sklar_1959}. 
\vspace{5mm}
\begin{theorem} [Sklar's Theorem] \label{thm: sklar}
Let $F_1,F_2,\cdots, F_n$ be given distribution functions in one dimension. Let $C_n$ be any n-dimensional copula. Then the function $G_n$ is defined by,
\begin{align}
    G_n \left( x_1,x_2,\cdots,x_n \right) = C_n \left(F_1(x_1),F_2(x_2),\cdots, F_n (x_n) \right),
\end{align}
is an $n$-dimensional distribution function with margins $F_1,F_2,\cdots,F_n$.
\end{theorem}

\vspace{5mm}
According to Theorem \ref{thm: sklar}, the function $G_n$ act as the cumulative distribution function (cdf). Therefore, from \cite{Sklar_1959}, the conditional cumulative distribution can be derived \citep{joe1996families}. This result is given in Property \ref{prp: conditional copula} for $n$ variables .

\vspace{5mm}

\begin{property}[Conditional Density] \label{prp: conditional copula}
Let $X$ be a continuous random variable and
$\mathbf{V}=(V_1,V_2,\ldots,V_n)$ be a random vector jointly distributed with $X$. For any $j\in\{1,2,\ldots,n\}$, let $\mathbf{V}_{-j}$ denote the vector obtained by removing $V_j$ from $\mathbf{V}$. Under the appropriate continuity and differentiability conditions, the conditional density of $X$ given $\mathbf{V}$ is expressed as:
\begin{equation} \label{eq: cond copula property}
f_{X\mid\mathbf{V}}(x\mid\mathbf{v})
=
c_{XV_j\mid\mathbf{V}_{-j}}(u_1,u_2)\,
f(x\mid\mathbf{v}_{-j}),
\end{equation}
where $u_1=F_{X\mid\mathbf{V}_{-j}}(x\mid\mathbf{v}_{-j})$ and
$u_2=F_{V_j\mid\mathbf{V}_{-j}}(v_j\mid\mathbf{v}_{-j})$.
\end{property}


\vspace{5mm}

With the results of Theorem \ref{thm: sklar} and Property \ref{prp: conditional copula}, we derive the conditional density of the model system of this study as follows:

\begin{equation}
    f(x_i \mid r_{i-\tau_1}, t_{i-\tau_2}) = \frac{f(x_i, r_{i-\tau_1}, t_{i-\tau_2})}{f(r_{i-\tau_1}, t_{i-\tau_2})}.
    \label{eq:cond_def}
\end{equation}

\noindent where $\tau_1$ and $\tau_2$ are the time lags of rainfall and temperature with soil moisture at time step $i$. Since soil moisture responds to atmospheric conditions with a delay rather than immediately, this delayed response was incorporated into the model via time lags. The time lag between soil moisture and each atmospheric variable was determined using cross-correlation analysis. For lag $\tau$, the correlation between soil moisture $X_i$ and an atmospheric variable $Y_{i-\tau}$ is,

\begin{align}\label{eq: corr_def}
    \operatorname{Corr}(X_i,Y_{i-\tau})
    = \frac{\sum_{i=\tau+1}^{n} (x_i - \bar{x})(y_{i-\tau} - \bar{y})}
    {\sqrt{\sum_{i=\tau+1}^{n} (x_i - \bar{x})^2}\,\sqrt{\sum_{i=\tau+1}^{n} (y_{i-\tau} - \bar{y})^2}},
\end{align}
and the optimum $\tau$ is found using the maximum,
\begin{align}\label{eq: corr}
    \tau^* = \underset{\tau \in \mathcal{T}}{\arg\max} \,
    \left| \operatorname{Corr}(X_i,Y_{i-\tau}) \right|.
\end{align}

The cross-correlation analysis showed a one-month lag between rainfall and soil moisture in all zones, and between soil moisture and temperature in the wet zone. This lag is denoted by $\tau$ hereafter.\\

Differentiating Sklar's theorem, the joint densities in the numerator and denominator of eq. \eqref{eq:cond_def} can be written as
\begin{align}
    f(x_i, r_{i-\tau}, t_{i-\tau} ; \boldsymbol{\theta})
        &= c_{XRT}\big(F(x_i), F(r_{i-\tau}), F(t_{i-\tau}); \boldsymbol{\theta}\big)\, f(x_i) f(r_{i-\tau}) f(t_{i-\tau}),
        \label{eq:joint_xrt} \\
    f(r_{i-\tau}, t_{i-\tau}; \theta_2)
        &= c_{RT}\big(F(r_{i-\tau}), F(t_{i-\tau}) ; \theta_2\big)\, f(r_{i-\tau}) f(t_{i-\tau}),
        \label{eq:joint_rt}
\end{align}

The trivariate copula density in eq. \eqref{eq:joint_xrt} is decomposed into bivariate copula densities using a
vine structure with $T$ as the root node (see right panel of Fig. \ref{fig:vine_comparison}):

\begin{align}
    c_{XRT}\big(F(x_i), F(r_{i-\tau}), F(t_{i-\tau});  \boldsymbol{\theta}\big)
    = c_{XT}\big(F(x_i), F(t_{i-\tau}); \theta_1\big)\,
      c_{RT}\big(F(r_{i-\tau}), F(t_{i-\tau}); \theta_2\big)\, \notag\\
      c_{XR \mid T}\big(F(x_i \mid t_{i-\tau}), F(r_{i-\tau} \mid t_{i-\tau}); \theta_3\big),
    \label{eq:vine}
    \end{align} where $\boldsymbol{\theta} = (\theta_1, \theta_2, \theta_3)$. 
Substituting eqs.~\eqref{eq:joint_xrt}--\eqref{eq:vine} into eq.~\eqref{eq:cond_def} gives

\begin{align}
    f(x_i \mid r_{i-\tau}, t_{i-\tau};\boldsymbol{\theta})
    = c_{XT}\big(F(x_i), F(t_{i-\tau}); \theta_1\big)\,
      c_{XR \mid T}\big(F(x_i \mid t_{i-\tau}), F(r_{i-\tau} \mid t_{i-\tau});\theta_3\big) \notag\\ \, f(x_i),
    \label{eq:cond_density_final}
\end{align}
\noindent where
\begin{align}
    F(x_i \mid t_{i-\tau}) &= \dfrac{\partial}{\partial F(t_{i-\tau})}
        C_{XT}\big(F(x_i), F(t_{i-\tau}) ; {\theta}_1\big), \\
    F(r_{i-\tau} \mid t_{i-\tau}) &= \dfrac{\partial}{\partial F(t_{i-\tau})}
        C_{RT}\big(F(r_{i-\tau}), F(t_{i-\tau}); {\theta}_2\big).
\end{align}
The probability of soil moisture depending on atmospheric stress defined by $W$ is given in eq. ~\eqref{eq:cond_density_final}. Since the aim is to evaluate the probability that soil moisture does not exceed a given level, $P(X \le x)$, under the observed atmospheric stress, the conditional distribution function is required. Therefore, after obtaining the conditional density, it is integrated from the lower limit of soil moisture, taken as $0.0001$, up to $x$. 
The conditional distribution function can be expressed as follows after substituting eq.~\eqref{eq:cond_density_final} :

\begin{align}
    &P\left(X \le x \mid W, \boldsymbol{\theta}\right) = F(x \mid r, t,\boldsymbol{\theta})
    =  \int_{x_0}^{x} f(s \mid r, t; \boldsymbol{\theta})\, ds \label{eq:cond_cdf_2} \\
    \qquad &= \int_{x_0}^{x} c_{XT}\big(F(s), F(t); \theta_1\big)\, 
       c_{XR \mid T}\big(F(s \mid t), F(r \mid t); \theta_3\big)\,
       f(s)\, ds, \label{eq:cond_cdf_3}
\end{align}

The marginal density of soil moisture $f(s)$ in
eq.~\eqref{eq:cond_cdf_3}, is obtained from the derivative of the marginal distribution
function $F(x)$. For this, $F(x)$ is estimated non-parametrically using a rank-based technique \citep{genest_2007}. Let $x_{(1)} < x_{(2)} < \cdots < x_{(n)}$ denote the observed
soil moisture values in the training data, given in ascending order. At each observed value, the distribution
function CDF is defined as
\begin{equation} \label{eq:rank_cdf}
	F\big(x_{(k)}\big) = \frac{\operatorname{rank}\big(x_{(k)}\big)}{n+1}, \qquad k = 1, \ldots, n.
\end{equation}
where eq. \eqref{eq:rank_cdf} defines $F(x)$ only at the observed values. However, computing
the conditional distribution function $F(x \mid r, t)$ in eq. \eqref{eq:cond_cdf_2}, requires both the distribution function
$F(x)$ and the density $f(x)$ at every soil moisture value $x \in (0, 1]$. Therefore, $F(x)$ is extended to all values of $x$ by piecewise linear interpolation. For two consecutive observed values $x_{(k)}$ and $x_{(k+1)}$ let the CDF
be $F(x_{(k)})$ and $F(x_{(k+1)})$. The two points $\big(x_{(k)}, F(x_{(k)})\big)$ and $\big(x_{(k+1)}, F(x_{(k+1)})\big)$ in CDF curve are
joined by a straight line. For any $x$ lying between $x_{(k)}$ and $x_{(k+1)}$, $F(x)$ is
read from the line,
\begin{align}
    F(x) = f(x) \left(x - x_{(k)}\right)
         + F\left(x_{(k)}\right), \quad x_{(k)} < x \leq x_{(k+1)}, \quad k = 0, 1, \ldots, n.
   \label{eq:rank_interp}
\end{align}
where 
\begin{align} \label{eq:rank_pdf}
    f(x) =\left(\frac{F\left(x_{(k+1)}\right) - F\left(x_{(k)}\right)}{x_{(k+1)} - x_{(k)}}\right), \quad x_{(k)} < x \leq x_{(k+1)}
\end{align}
Thus, the resulting $F(x)$ is a piecewise linear empirical distribution function. Therefore, $f(x)$ between any two points is the slope of the line in eq. \eqref{eq:rank_pdf}.\\

Furthermore, the integral in eq. \eqref{eq:cond_cdf_3} has no closed form and hence it is evaluated
numerically using trapezoidal rule on a grid on the domain of $x$ with grid size $\Delta s = (1 - x_0)/(G - 1)$. With that, we can calculate the BSI,
    \begin{align}
        \text{BSI}
        &= \Phi^{-1}\!\left( P\left( X \le x \mid W,
           \boldsymbol{\theta} \right) \right)
             \label{eq:bsi}
    \end{align}

\noindent where $\Phi^{-1}$ is the inverse of the standard normal distribution function and the copula parameters were estimated using the maximum likelihood estimation method in R.

\medskip

\begin{theorem}[Conditional Uniqueness of the BSI under a Specified Dependence Structure]
\label{thm: uniqueness}
Let $\mathcal{M}_{\mathcal{D}}$ denote a calibrated copula model system. Then there exists a unique index $\operatorname{I}$ constructed using the one-dimensional conditional cumulative distribution function $F_{X\mid W}^{\mathcal{D}}(x)$,
\begin{equation}
\operatorname{I}_{\mathcal{D}}(x\mid W)
=
\Phi^{-1}\left(
F_{X\mid W}^{\mathcal{D}}(x)
\right),
\label{eq3}
\end{equation}
provided that $\mathcal{M}_{\mathcal{D}}$ is characterized by a fixed dependence structure $\mathcal{D}$ for the same calibrated data.
\end{theorem}

\begin{proof}
For a fixed dependence specification $\mathcal{D}$ for model $\mathcal{M}_{\mathcal{D}}$, the conditional cumulative distribution $F_{X\mid W}^{\mathcal{D}}(x)$ is unique. Since the inverse standard normal cumulative distribution function $\Phi^{-1}$ is one-to-one on $(0,1)$, the resulting index $\operatorname{I}$ is uniquely determined. Consider two dependence structures
$\mathcal{D}_1$ and $\mathcal{D}_2$ for which
\begin{equation}
F_{X\mid W}^{\mathcal{D}_1}(x)
\neq
F_{X\mid W}^{\mathcal{D}_2}(x).
\end{equation}
By the injectivity of $\Phi^{-1}$, their corresponding
$\operatorname{I}$ values must also differ, such that
\begin{equation}
\operatorname{I}_{\mathcal{D}_1}(x\mid W)
\neq
\operatorname{I}_{\mathcal{D}_2}(x\mid W).
\end{equation}
\end{proof}

\section{Results and Discussion}\label{section3}

In this section we showcase the results obtained by executing the model system explained in Section \ref{section2}. The case study consists of investigating drought risks in three different agro-ecological zones in Sri Lanka, specifically where the paddy growth is high.

\subsection{Overview of the data}
Classical agro-ecological zones are established through the integration of multiple environmental factors \citep{fischer_2021}. In Sri Lanka, these zones are classified as dry, intermediate, and wet zones \citep{NRMC_AER, FAO_AER}. These zones respectively receive an average annual rainfall of $<$1750\,mm, 1750--2500\,mm, and $>$2500\,mm \citep{Jayawardane_2001}. Because of these climatic differences over the long term periods, soil in each of these regions have different baselines. \\

Paddy is a staple agricultural crop in Sri Lanka, and its cultivation is carried out during two main seasons, referred to as \textit{Yala} (May-Aug) and \textit{Maha} (Sep-Mar). Although all districts contribute to paddy production (with the exception of Jaffna district during Yala season), the variability of soil moisture, among other factors, remains a key variable in determining its yield \citep{karunarathne_2026}. We investigate the variation of soil moisture across the three major agro-climatological zones of Sri Lanka using our new index. To represent these contrasting conditions, one district was selected from each of the three zones. Spatial homogeneity of soil moisture within one agro-climatological zone is assumed to facilitate the analysis. However, this assumption may not fully capture localized variations in soil moisture, and thus accounts for a limitation of the study. In order to increase the suitability of this work into reflecting the impact of key atmospheric conditions on paddy cultivation, we have selected the district from each zone that produces the highest yield of the crop, in terms of cultivation area, over 40 years of weather \citep{Census}. The selected districts with their paddy cultivation area are given below. The codes used throughout the text for each district are indicated in parenthesis.
    \begin{itemize}
        \item Ampara district with $154052$ acres from Dry zone (DZ: A)
        \item Kurunegala with $45042$ acres from Intermediate zone (IZ: K)
        \item Rathnapura with $11750$ acres from Wet zone (WZ: R)
    \end{itemize}

The observations for three variables; (a) Monthly average rainfall (mm/day), (b) temperature at 2 meters range, (c) soil moisture (0-5 cm in \%) were extracted from National Aeronautics and Space Administration (NASA) database \citep{NASApower} for the period spanning Jan 1981 to Dec 2025. The temperature at $2$ m range is defined as the monthly average of the daily difference between the maximum and minimum hourly air (dry bulb) temperature at 2 meters above the surface of the earth ($^\circ$C) \citep{NASApower}. To ensure numerical stability, value $0$ in data was set to $1 \times 10^{-4}$. In choosing copula to capture extreme dependencies between variable pairs described in Section \ref{section2}, BB7 copula is used (see Table \ref{tab:zone_copula}). This copula, also known as the Joe-Clayton copula, is an asymmetric two-parameter Archimedean family copula that can capture extreme tail dependencies. The two parameters in BB7 is important in capturing extreme dependencies on two tails independent of each other. 
Of available data 70\% of training data (Jan 1981 to Jun 2012) were used for parameter estimation and the remaining 30\%  (Jul 2012 to Dec 2025) were used for testing. The estimated parameters are presented in Table \ref{tab:zone_copula}.
\begin{table}[ht!]
\caption{Kendall's tau, copula rotation, and the estimated copula parameters for each zone.}
\label{tab:zone_copula}
\centering
\renewcommand{\arraystretch}{1.15}
\begin{tabularx}{0.8\linewidth}{>{\raggedright\arraybackslash}X|>{\raggedright\arraybackslash}X|>{\centering\arraybackslash}X|>
{\centering\arraybackslash}X|>{\centering\arraybackslash}X}
\hline
Zone &Variable Pair &Kendall's $\tau$ & BB7 Rotation & Parameter estimates \\
\hline
\multirow{3}{*}{DZ:A }
& $(X,T)$& $  -0.629$ &$90 ^\circ$  & 1.001, 2.229 \\
&$(R,T)$& $-0.413$ & $270 ^\circ$ &1.938, 0.041 \\
&$(XR \mid  T)$&  &  $0 ^\circ$ & 1.086, 0.687\\
\hline
\multirow{3}{*}{IZ:K}
& $(X,T)$& $-0.340$ & $270 ^\circ$ &1.142, 0.927 \\
&$(R,T)$& $-0.250$ & $270 ^\circ$ & 1.047, 0.758  \\
&$(XR \mid  T)$&  & $0 ^\circ$ &1.147 , 0.430\\
\hline
\multirow{3}{*}{WZ:R }
& $(X,T)$&$-0.322$ &$270 ^\circ$&1.139, 0.878  \\
&$(R,T)$& $-0.346$ & $270 ^\circ$ & 1.001, 1.141 \\
&$(XR \mid  T)$&  & $0 ^\circ$ &1.793, 0.317\\
\hline
\end{tabularx}

\vspace{1ex}
\begin{minipage}{\linewidth}
\footnotesize
Note: The BB7 (Joe--Clayton) copula distribution function is,
\begin{equation}
    C(u,v;\theta,\delta) = 1 - \Big(1 - \big[\big(1-(1-u)^{\theta}\big)^{-\delta}
    + \big(1-(1-v)^{\theta}\big)^{-\delta} - 1\big]^{-1/\delta}\Big)^{1/\theta},\notag
\end{equation}
where $u, v \in [0,1]$, $\theta \ge 1$ and $\delta > 0$.
\end{minipage}
\end{table}

\begin{figure}[htbp]
    \centering
    \includegraphics[width=\linewidth]{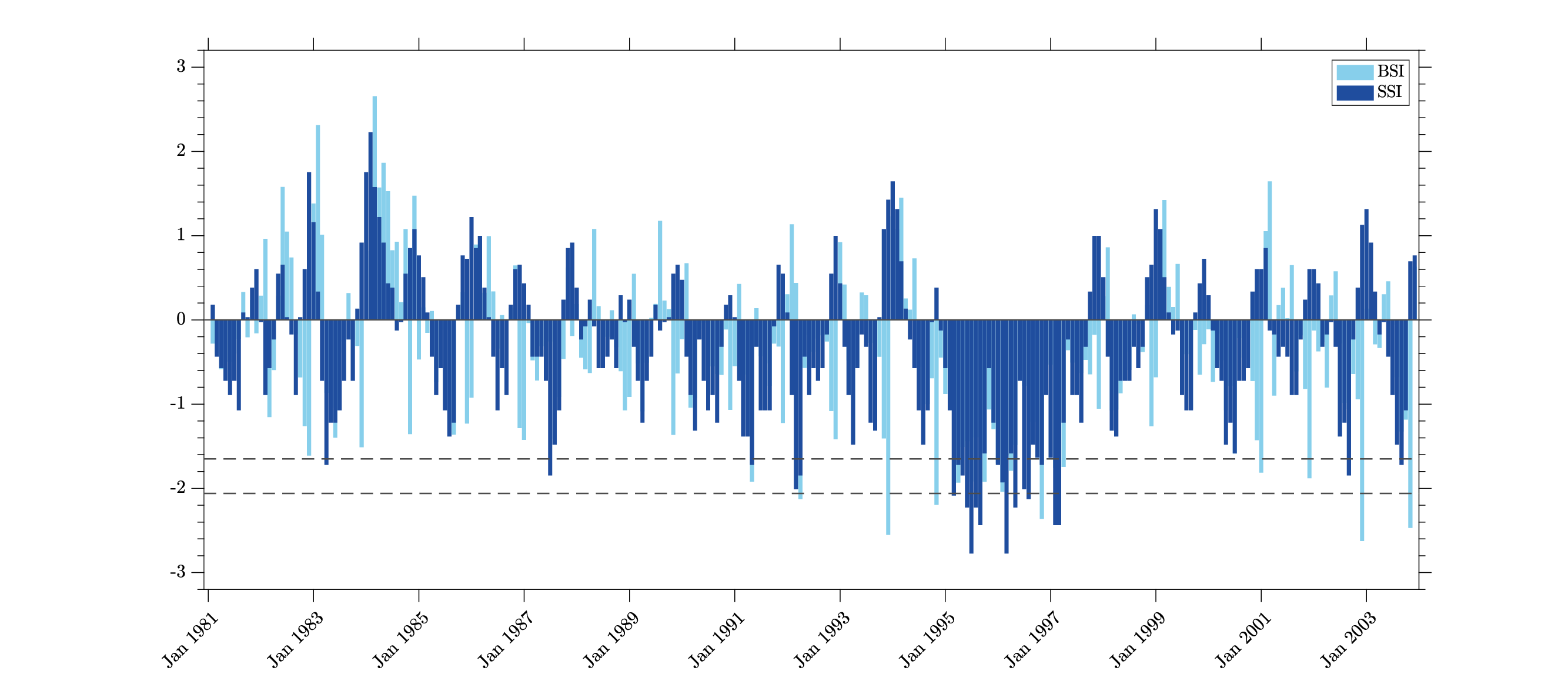}\\[-2pt]
    \includegraphics[width=\linewidth]{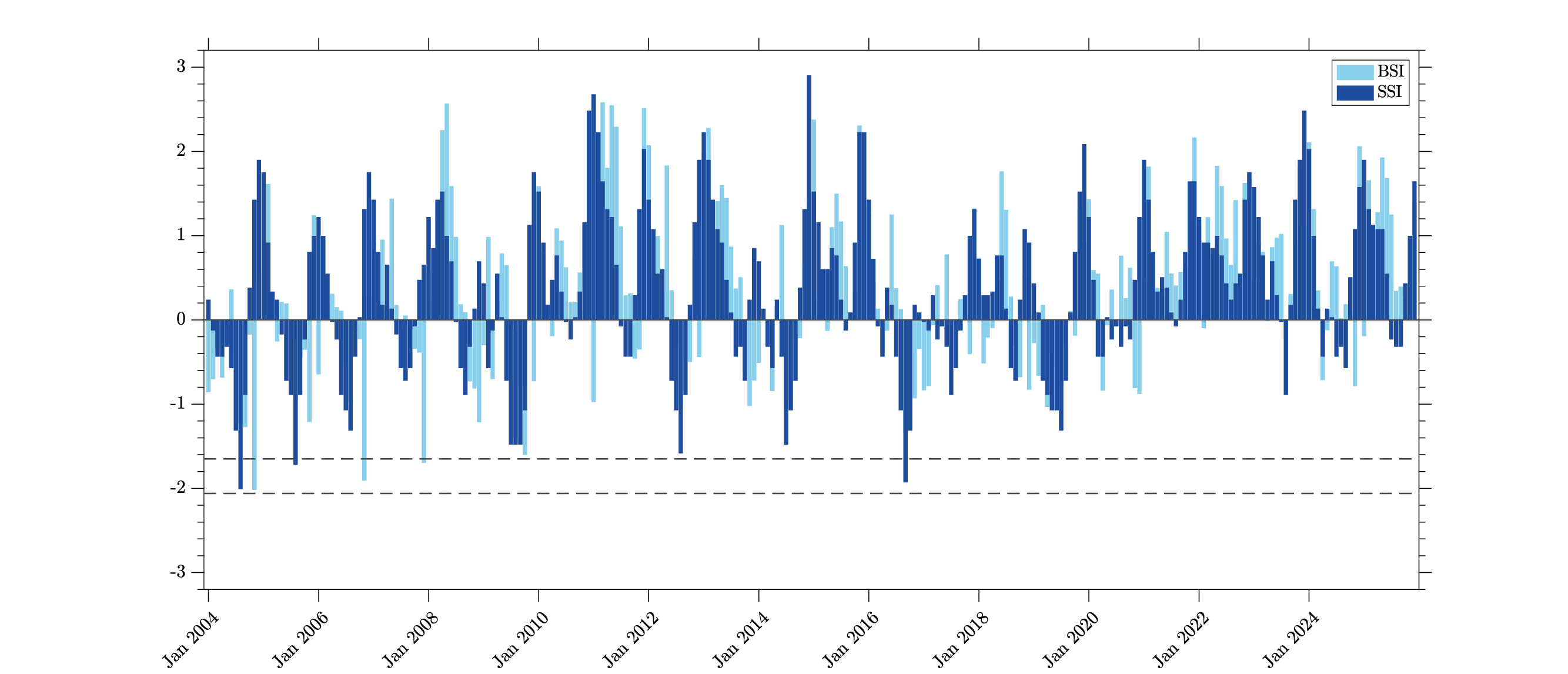}
    \caption{Dry zone (Ampara) monthly BSI and SSI. Dashed lines at $-1.65$
    and $-2.06$ mark the severe and extreme drought thresholds.}
    \label{fig:BSI_SSI_DZ}
\end{figure}

\subsection{Index construction}
The proposed index (BSI), was constructed for the entire study period, covering both the training and testing periods. Therefore, BSI includes data from both seen and unseen data. Our index is compared with the Standardized Soil Moisture Index (SSI) that is constructed directly from observed soil moisture data (see eq. \eqref{SSI}). 
\begin{equation}
    \text{SSI} = \Phi^{-1}\big(P(X\leq x)\big).
    \label{SSI}
\end{equation}
The agreement between the two indices was measured using the root mean square error (RMSE),
\begin{equation}
    \text{RMSE} = \dfrac{1}{\sqrt{n}} \lVert \text{BSI}_i - \text{SSI}_i \rVert,
    \label{RMSE}
\end{equation}
where $n$ is the number of data (months) during the period considered. Table~\ref{tab:rmse_periods} reports the RMSE for historical drought periods. \\

\subsection{Drought periods}
To examine how BSI behaves under atmospheric conditions, several historical drought periods reported in Sri Lanka were selected: 1982--1983, 1985--1989, 1992--1996, 1999--2004,
2010--2017, and 2023 \citep{gunawardhana_2015,abeysingha_2020,senatilleke2023monitoring, ReliefWeb2023, ReliefWeb2014, ReliefWeb2020, DMC_DesInventar, acaps2017drought, cbsl2019annual, rekha2014farmers, fao2024srilanka}. With respect to the data split, four of these drought periods (1982--1983, 1985--1989, 1992--1996, and 1999--2004) lie entirely within the training period. The 2010--2017 drought spans both periods, with Jan 2010 to Jun 2012 in the training period and Jul 2012 to Dec 2017 in the testing period, while the 2023 drought lies entirely within the testing period. The dry spell recorded during 2010-2017 shows most dry conditions near 2017 and therefore this drought is counted under the testing period.\\

\begin{center}
 \small
\captionsetup{hypcap=false}
\captionof{table}{RMSE between the BSI and SSI for the drought periods in each climatic zone. The first 4 droughts are from the training period and last two droughts are from testing period.}
\label{tab:rmse_periods}
\setlength{\tabcolsep}{5pt}
 \begin{tabular}{@{}lccccccc}
\toprule
 \multirow{2}{*}{Zone} & \multicolumn{6}{c}{Drought period} \\
 \cmidrule(lr){2-7}
 & 1982--1983 & 1985--1989 & 1992--1996 & 1999--2004 & 2010--2017 &  2023 & \\
 \midrule
 DZ:A &   1.2529&0.8332& 1.0367&  1.1227& 0.8812&0.6797 \\
 IZ:K &  1.089&0.6287&0.7863&0.5700& 0.5764& 0.5376  \\
 WZ:R & 1.1161& 0.7037&0.8474&0.6442& 0.7688&0.9593 \\
\bottomrule
 \end{tabular}
\end{center}
\begin{figure}[htbp]
    \centering
    \includegraphics[width=\linewidth]{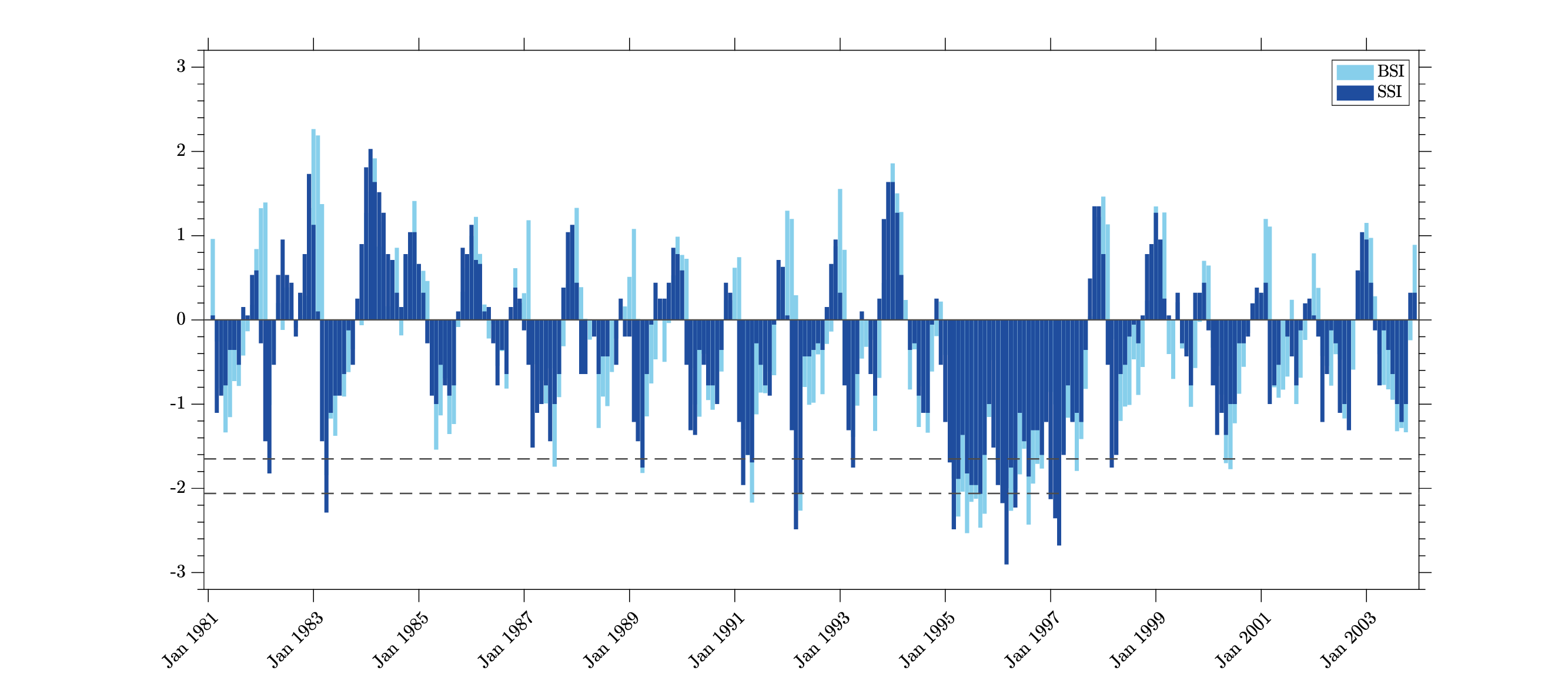}\\[-2pt]
    \includegraphics[width=\linewidth]{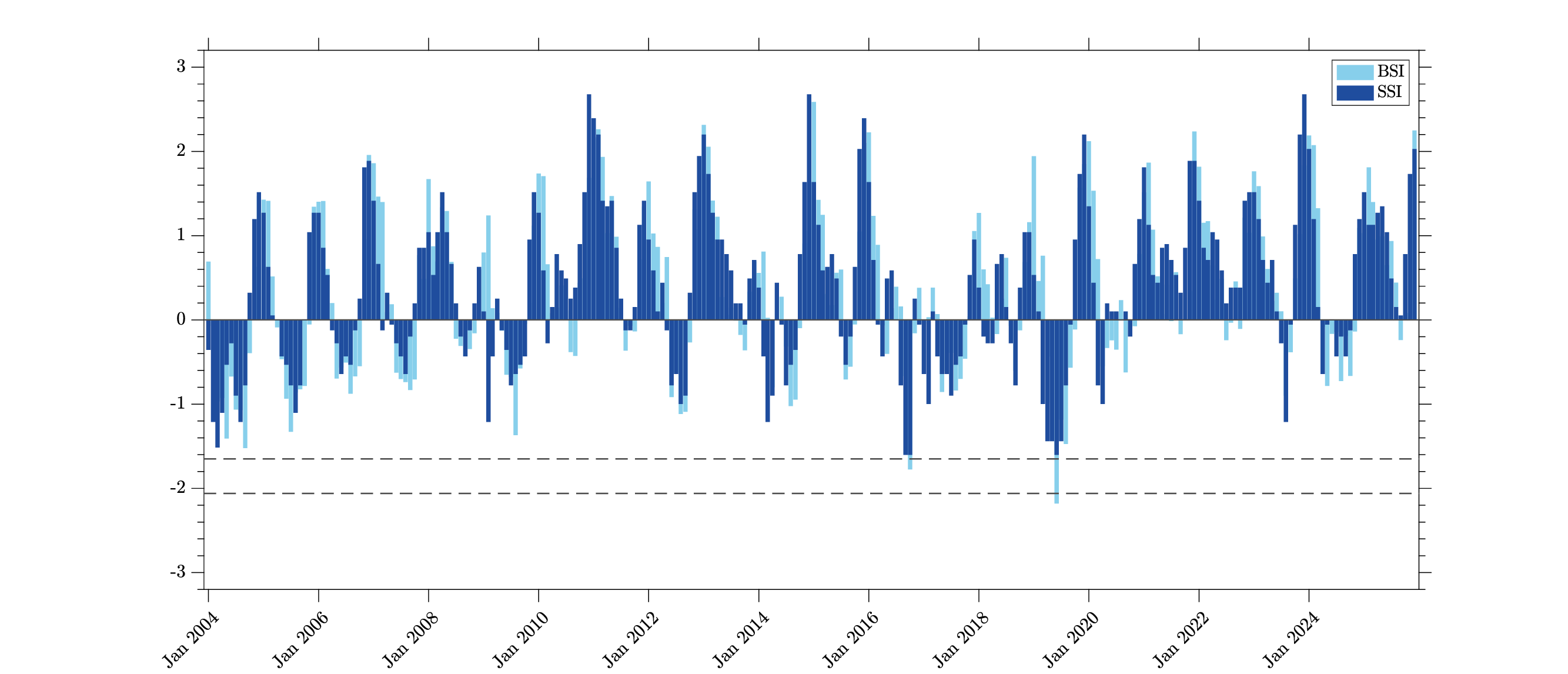}
    \caption{Intermediate zone (Kurunegala) monthly BSI and SSI. Dashed lines at $-1.65$
    and $-2.06$ mark the severe and extreme drought thresholds.}
    \label{fig:BSI_SSI_IZ}
\end{figure}

\begin{figure}[htbp]
    \centering
    \includegraphics[width=\linewidth]{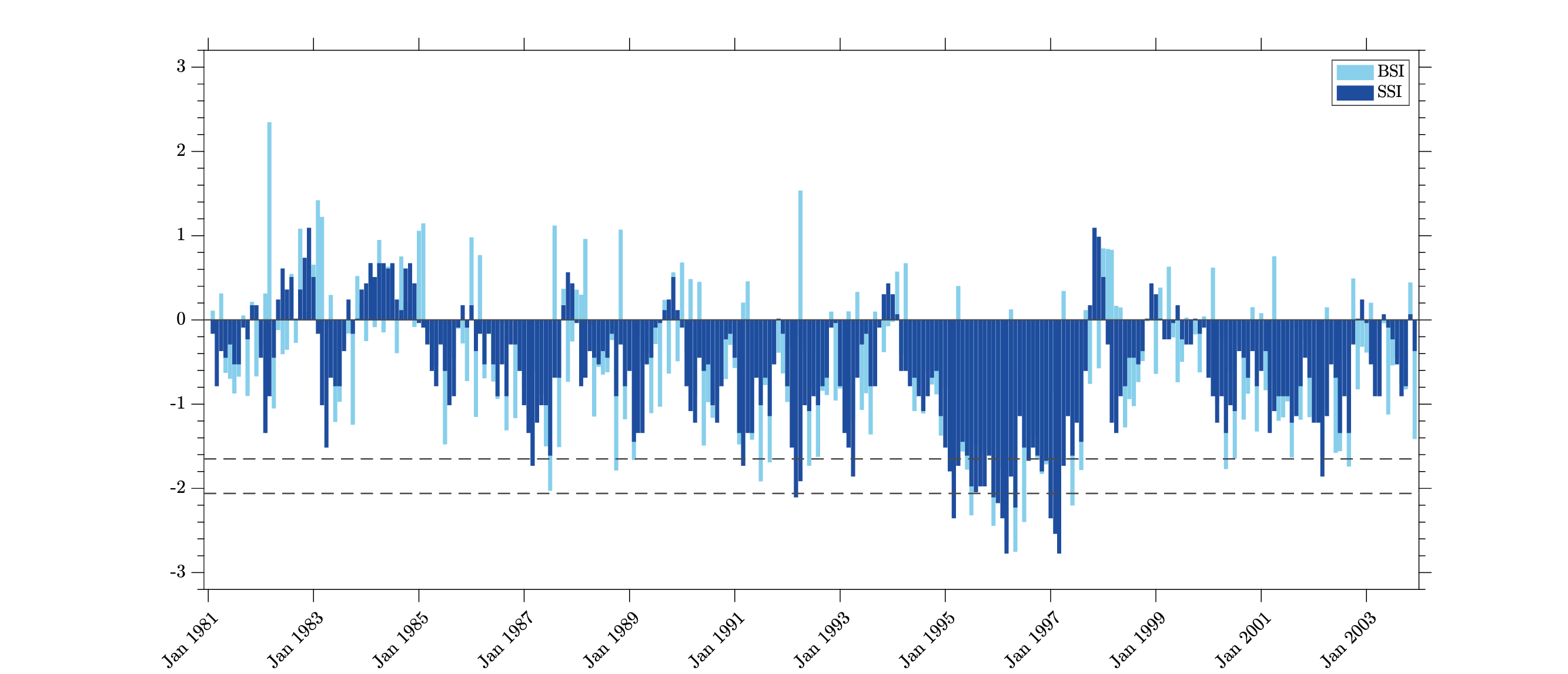}\\[-2pt]
    \includegraphics[width=\linewidth]{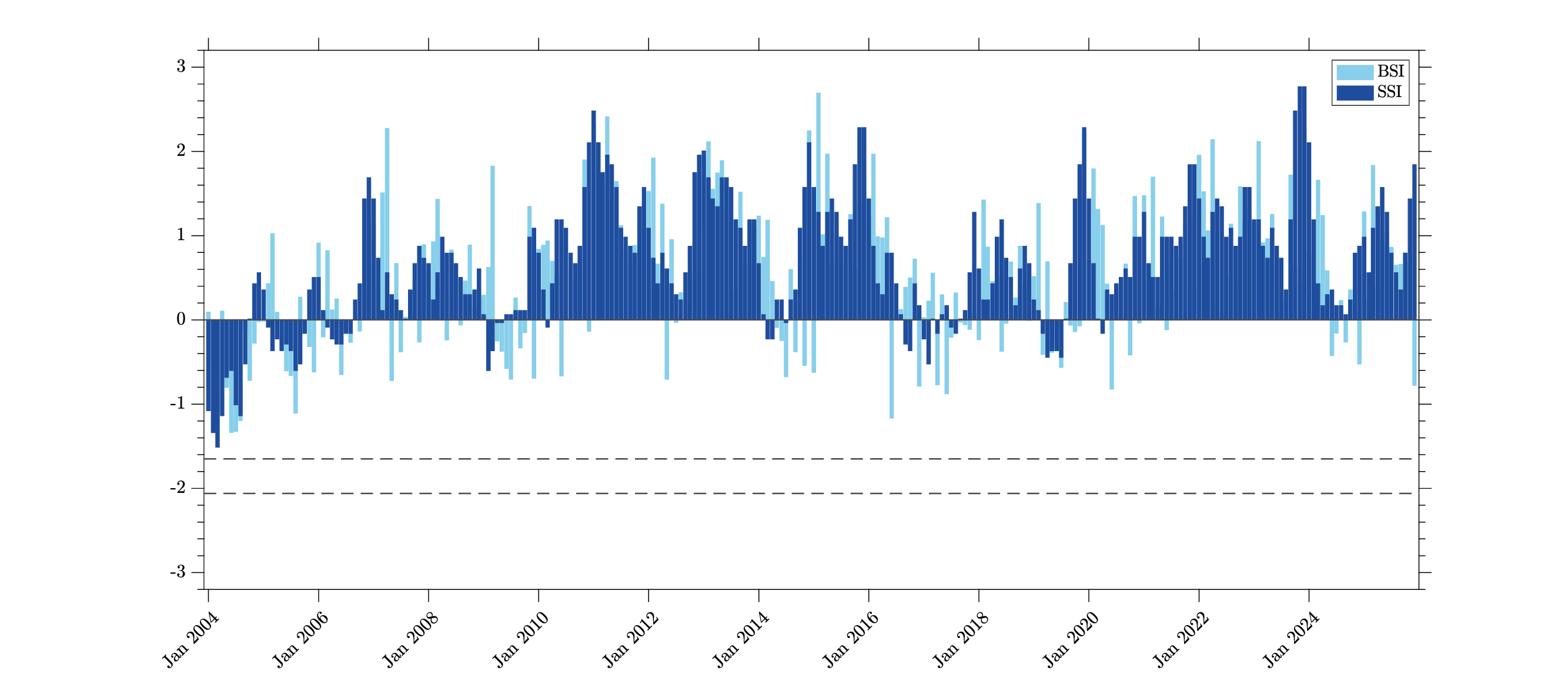}
    \caption{Wet zone (Rathnapura) monthly BSI and SSI. Dashed lines at $-1.65$
    and $-2.06$ mark the severe and extreme drought thresholds.}
    \label{fig:BSI_SSI_WZ}
\end{figure}

\medskip

In the DZ, the difference between the maximum and minimum temperatures is considerably smaller than in the other two zones (see T-R Fig. \ref{contour_original_a}), reflecting the relatively persistent dry conditions in the Ampara district. Under this narrow temperature range, soil moisture exhibits a substantially greater sensitivity to temperature, resulting in more pronounced changes in its dynamics compared to the IZ and WZ. This is reflected in the markedly steeper rate of change of soil moisture with respect to temperature in the DZ. This suggests that soil moisture dynamics in the DZ are considerably more sensitive to temperature variations than those in the IZ and WZ.
\begin{equation}
    \left|\frac{d\,(x)}{dT}\right|_{\text{DZ}} \gg \left|\frac{d\,(x)}{dT}\right|_{\text{IZ,WZ}}
\end{equation}

\vspace{2mm}

Furthermore, in DZ, rainfall is concentrated at the lowest min-max temperature gaps and drops to almost zero once the gap exceeds about $5\,^{\circ}$C (see Fig. \ref{contour_original_a}). In IZ and WZ, rainfall decreases gradually over a much wider range of temperature gap (see Fig. \ref{contour_original_b} and \ref{contour_original_c}). As a result, rainfall has an intense gradient of change w.r.t temperature in DZ compared to the other two zones.\\
\begin{equation}
    \left|\frac{d\,(r)}{dT}\right|_{\text{DZ}} \gg \left|\frac{d\,(r)}{dT}\right|_{\text{IZ,WZ}}
\end{equation}

\vspace{2mm}
In all three zones, soil moisture increases with rainfall (see Fig. \ref{contour_original_a}, \ref{contour_original_b}, and \ref{contour_original_c}), showing a positive dependence. In DZ and IZ, most rainfall values are low, and soil moisture increases sharply within this low-rainfall range. In WZ, soil moisture increases more gradually over a wider range of rainfall. Therefore, this behaviour reflects that soil moisture in DZ and IZ responds quickly even to small amounts of rainfall.

\begin{equation}
    \left|\frac{d\,(x)}{dR}\right|_{\text{DZ, IZ}} > \left|\frac{d\,(x)}{dR}\right|_{\text{WZ}}
\end{equation}

\vspace{1mm}

\begin{figure}[htbp]
    \centering
    \begin{subfigure}{\textwidth}
        \centering
        \includegraphics[width=\textwidth]{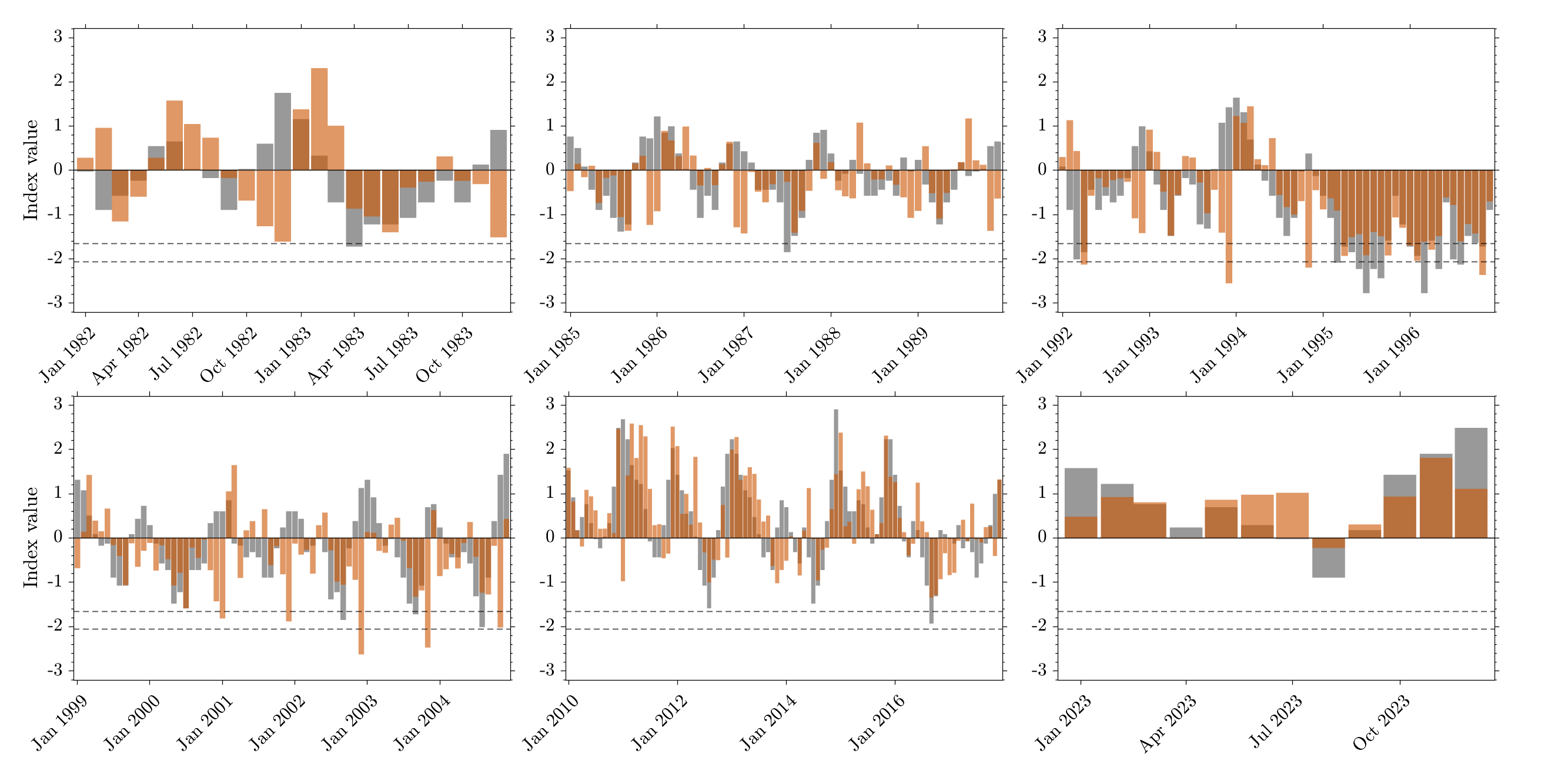}
        \caption{DZ:A}
        \label{fig:bsi_ssi_periods_a}
    \end{subfigure}

    \vspace{0.4cm}

    \begin{subfigure}{\textwidth}
        \centering
        \includegraphics[width=\textwidth]{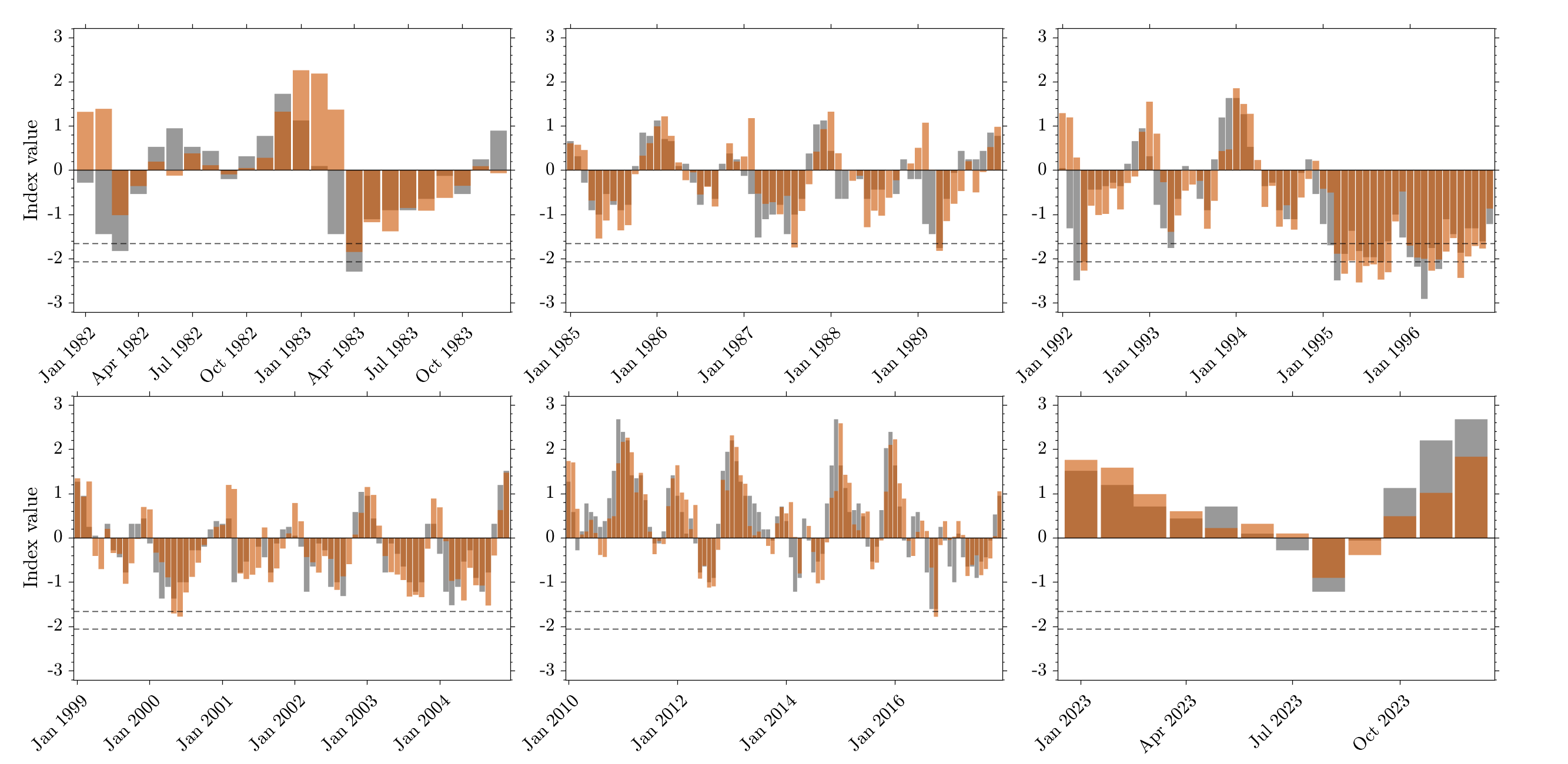}
        \caption{IZ:K}
        \label{fig:bsi_ssi_periods_b}
    \end{subfigure}

    \vspace{0.4cm}

    \begin{subfigure}{\textwidth}
        \centering
        \includegraphics[width=\textwidth]{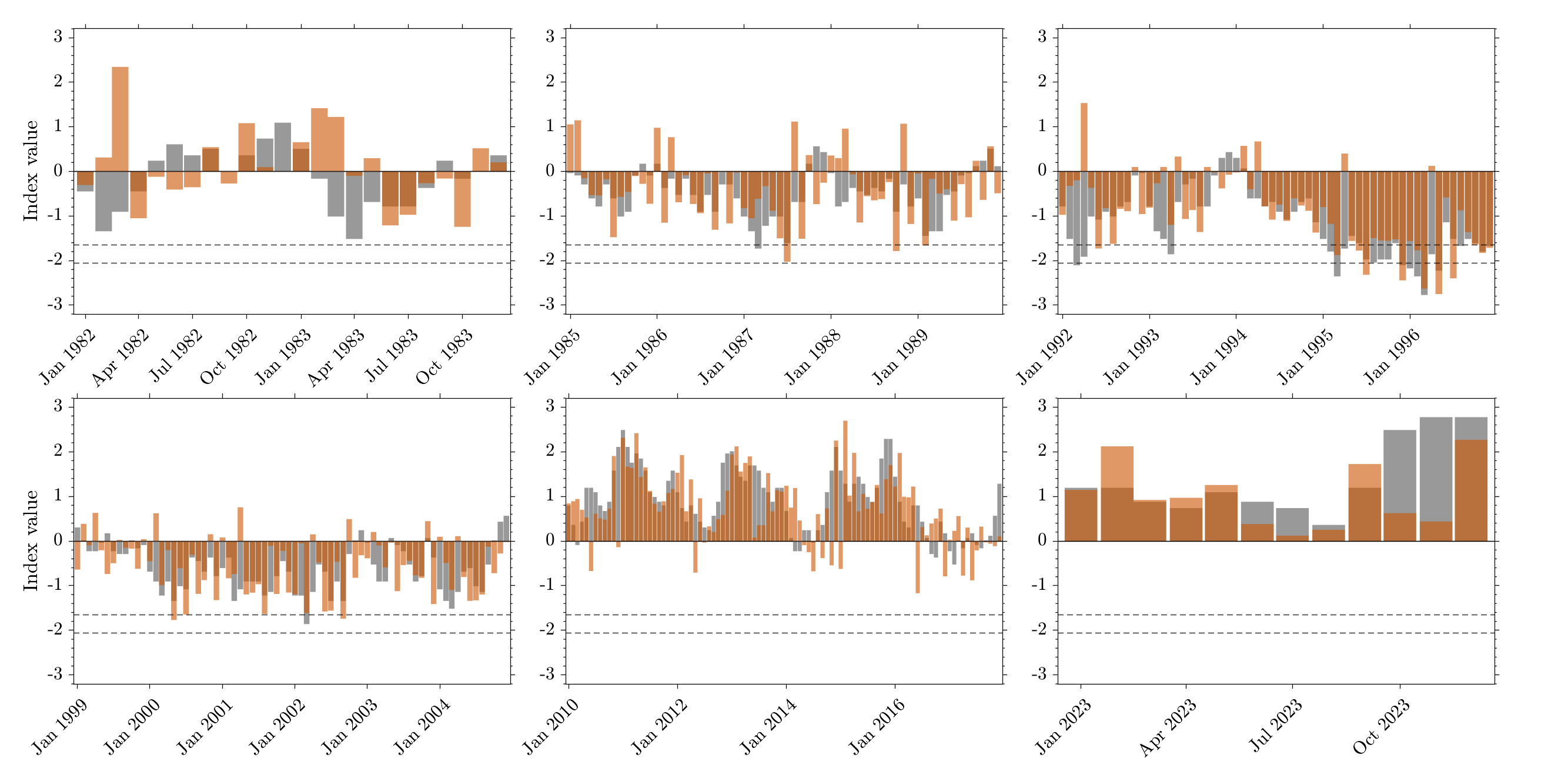}
        \caption{WZ:R}
        \label{fig:bsi_ssi_periods_c}
    \end{subfigure}

    \caption{Comparison of BSI (orange) vs SSI (grey) during the selected drought periods 1982--1983, 1985--1989, 1992--1996,
    1999--2004, 2010--2017, and 2023 for (a) DZ:A, (b) IZ:K, and (c) WZ:R. }
    \label{fig:bsi_ssi_periods}
\end{figure}

\medskip

Of all drought periods, Ampara (DZ) is severely affected by the prolonged $1995$--$1996$ drought
(see Fig. \ref{fig:bsi_ssi_periods_a}). This is because the baseline of DZ is already dry, and
soil moisture shows a strong negative dependence on temperature (see
Fig. \ref{contour_original_a}). Therefore, a prolonged drought makes the existing soil conditions even drier, and only high rainfall can increase moisture levels. Both BSI and SSI identify the other drought periods recorded in Ampara, specifically $1983$, $2001$, $2003$, $2013$--$2014$, and $2016$--$2017$, with indices being negative (see Fig. \ref{fig:bsi_ssi_periods_a}).\\

In Kurunegala (IZ), both BSI and SSI capture the recorded drought periods in close agreement (see
Fig. \ref{fig:bsi_ssi_periods_b}). Similar to DZ, the prolonged $1995$--$1996$ drought appears as
the most extreme drought event among all the periods considered, with both indices remaining below the drought thresholds for most months. Both BSI and SSI also identify the other drought periods
recorded in Kurunegala, specifically $1983$, $1992$, $2000$, $2003$--$2004$, and $2016$--$2017$,
with indices being negative. While SSI captures the drought conditions using soil moisture alone,
BSI incorporates rainfall and temperature, so the magnitude of BSI increases or decreases relative
to SSI according to the atmospheric conditions. For example, in early $1982$ SSI indicates dry
conditions, while BSI remains positive.\\

 Rathnapura (WZ) is also mainly affected by the $1995$--$1996$ drought, during which both BSI and SSI fall below the extreme drought threshold (see Fig. \ref{fig:bsi_ssi_periods_c}). This is because the baseline of WZ is wet, and only a long period of rainfall deficit can reduce soil moisture to drought levels. SSI shows long, persistent negative periods, since soil moisture reflects the rainfall accumulated over previous months and therefore changes slowly. In contrast, BSI responds to the conditions of each month and varies more from month to month. As a result, BSI can indicate the onset of dry or wet conditions earlier than SSI.\\

\subsection{Preservation of the copula dependence structure in forecasted data}

For each of the three study zones, DZ:A, IZ:K, and WZ:R, the monthly rainfall, temperature range and soil moisture were modeled individually using seasonal autoregressive integrated moving average (SARIMA) models. Each series was split into training (70\% split) and testing (30\% split) sets. Stationarity of the training data was examined using the Augmented Dickey--Fuller (ADF) \citep{dickey_1979}, Phillips--Perron (PP) \citep{phillips_1988}, and Kwiatkowski--Phillips--Schmidt--Shin (KPSS) \citep{kwiatkowski_1992} tests, and first-order differencing was applied to series found to be non-stationary. To account for the annual cycle, seasonal differencing at lag 12 was also performed, and the autocorrelation (ACF) and partial autocorrelation (PACF) functions of the seasonally differenced series were used to identify candidate non-seasonal autoregressive (AR) and moving average (MA) terms. Among the candidate models, the one with the lowest AIC was selected. The adequacy of each selected model was assessed using residual plots, histograms, Quantile--quantile (Q--Q) plots and the residual ACF, and its predictive performance was evaluated over the test period using one-step-ahead forecasts. The selected models (see Table \ref{tab:best_models}) were then used forecast monthly values over the test period and for the year 2026. \\

\begin{figure}[!htbp]
    \centering
    \captionsetup[subfigure]{skip=1pt}
    \begin{subfigure}{\textwidth}
        \centering
        \includegraphics[width=\textwidth]{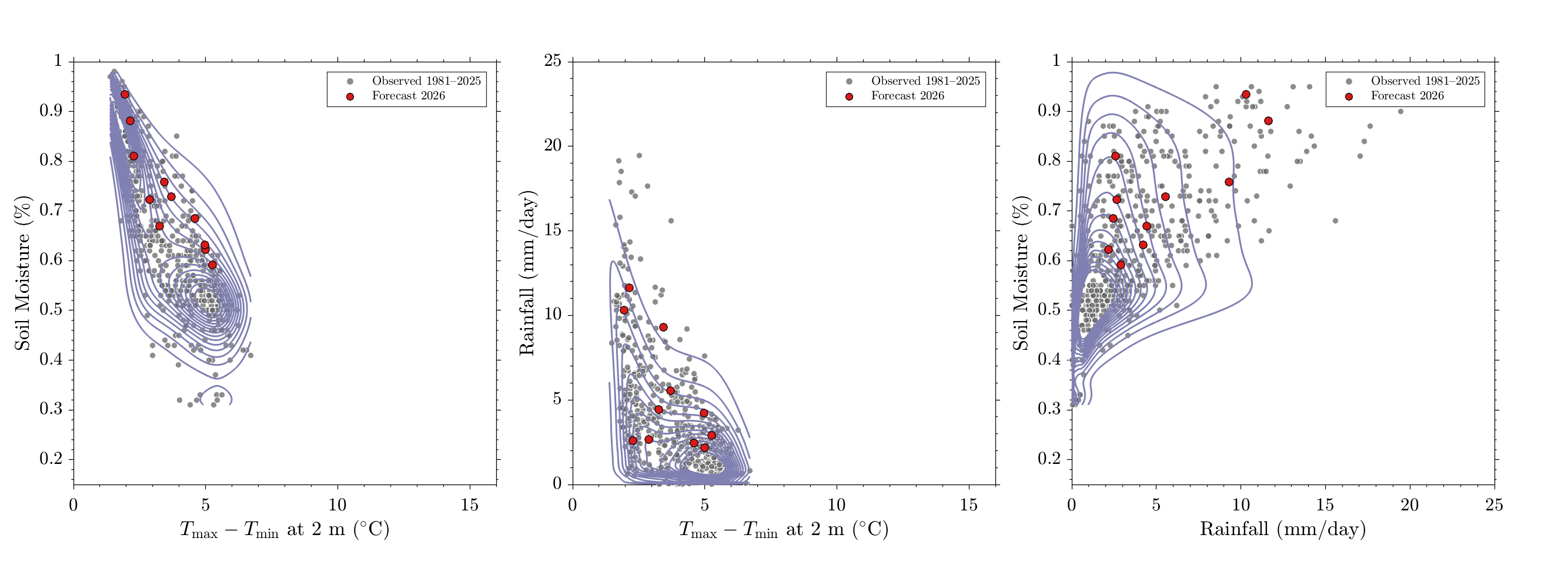}
        \label{fig:contours_ampara}
    \end{subfigure}\\[2pt]
    \begin{subfigure}{\textwidth}
        \centering
        \includegraphics[width=\textwidth]{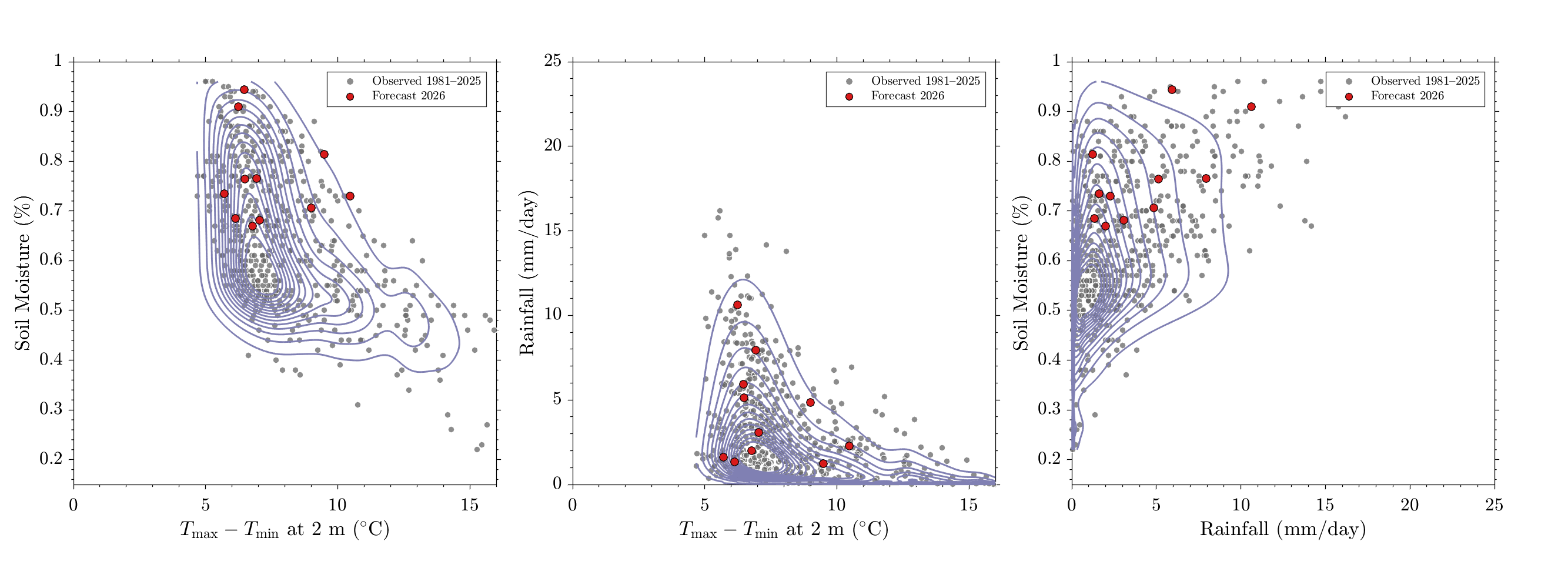}
        \label{fig:contours_kuru}
    \end{subfigure}\\[2pt]
    \begin{subfigure}{\textwidth}
        \centering
        \includegraphics[width=\textwidth]{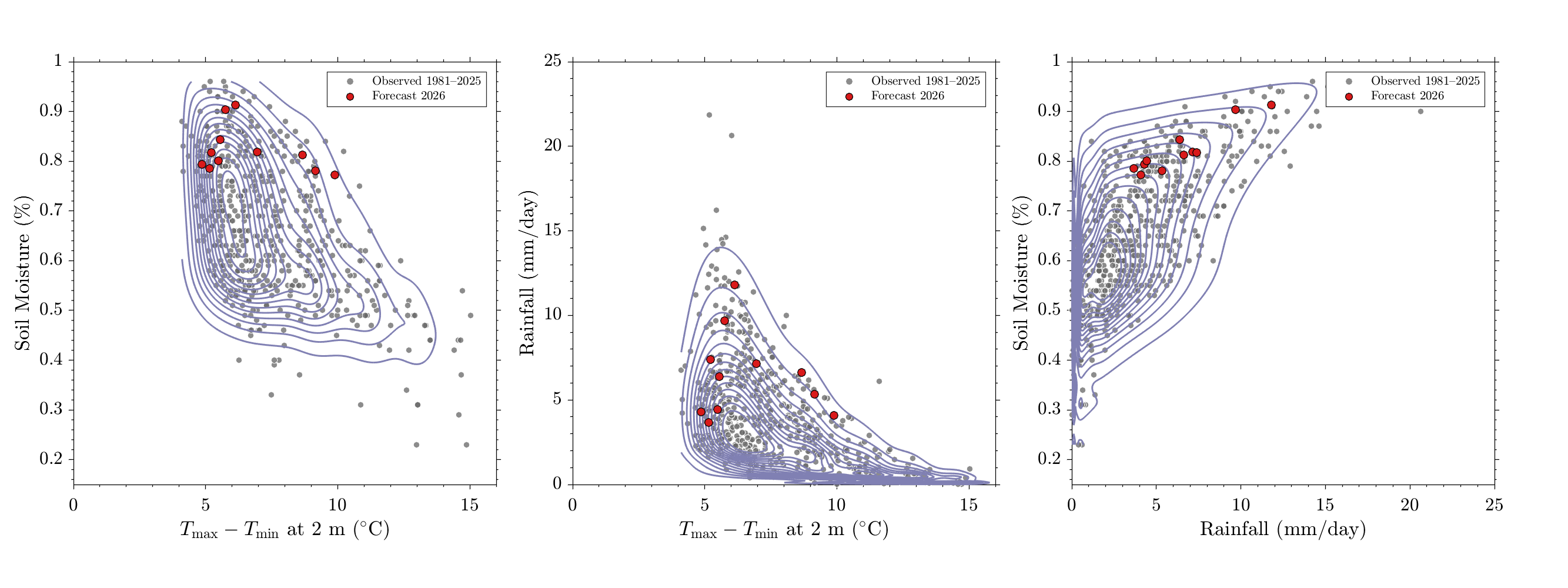}
        \label{fig:contours_rath}
    \end{subfigure}
  \caption{The contours show the joint densities obtained from the BB7 copulas fitted to the observed data (1981--2025), and the grey points are the observed data. The red points are the SARIMA forecasts for 2026, overlaid on the same contours. The forecasts fall within the contour regions of the observed joint densities in all three zones.}
    \label{fig:forecast_contours}
\end{figure}

To assess whether the forecasts preserve the dependence structure identified for the observed data (see Fig. \ref{fig:forecast_contours}), the forecasted $R$, $T$, and $X$ for 2026 were overlaid on the joint density contours of the fitted copula models (see Fig.~\ref{fig:forecast_contours}). In all three agro-ecological zones, the forecasted points follow the same directional patterns as the observed data. The dependence among the forecasts is therefore maintained in the forecast period, which supports the use of fitted copula models for the assessment of drought risk under the forecast conditions.

\begin{table}[htbp]
\centering
\caption{Best fitted SARIMA models for each zone}
\begin{tabular}{lccc}
\toprule
Zone & R & T &X\\
\midrule
DZ:A  & SARIMA$(1,0,2)(1,1,1)_{12}$  & SARIMA$(1,0,2)(1,1,1)_{12}$ & SARIMA$(1,1,3)(1,1,1)_{12}$\\
IZ:K & SARIMA$(2,0,0)(0,1,1)_{12}$  & SARIMA$(1,0,2)(0,1,1)_{12}$ & SARIMA$(3,1,1)(1,1,1)_{12}$\\
WZ:R & SARIMA$(2,0,0)(0,1,1)_{12}$   & SARIMA$(2,0,3)(1,1,1)_{12}$& SARIMA$(1,1,3)(1,1,1)_{12}$\\
\bottomrule
\end{tabular}
\label{tab:best_models}
\end{table}

\section{Conclusion}\label{section4}
In this study, we introduced the new soil moisture index (BSI), that
describes surface soil moisture as a function of  dependence on atmospheric stress.
Unlike conventional indices constructed solely from historical observations of the target
variable, the BSI treats the atmosphere and the soil as two interconnected systems and
links them. The joint behavior of soil moisture, rainfall, and temperature was modeled using a D-vine copula, enabling BSI to capture how rainfall deficits and elevated temperatures jointly drive soil
moisture towards drought conditions. The BB7 copula family, which accounts for independent upper
and lower tail dependencies, was selected at all study locations, with rotated versions used
for negatively dependent variable pairs. This selection highlights the importance of
asymmetric tail dependence in this relationship, particularly under extreme conditions, which cannot be represented by conventional single-variable indices. When applied to three contrasting agro-ecological zones of Sri Lanka, the BSI identified the major historical drought events identified by the conventional SSI, including the prolonged
drought of the mid-1990s. However, the level of agreement between the two indices varied
with climate. In the dry zone,
persistently low soil moisture limits the sensitivity of the SSI to further atmospheric
stress, suggesting that the BSI may provide additional information precisely where soil
moisture alone is least informative.\\

The proposed framework was further evaluated using rainfall, temperature and soil moisture
forecasts obtained from SARIMA models. The forecast values align with the existing dependence patterns in all three zones, although the estimated copula
parameters differed in magnitude. This consistency indicates that the dependence structure captured by the framework remains stable beyond the observed period, enabling soil moisture conditions to be assessed and anticipated from both observed and forecast atmospheric information. Nevertheless, the present analysis has several limitations. It is restricted to surface soil moisture (0--5\,cm) and to a single representative district per zone, assuming spatial homogeneity of soil moisture within each zone. In addition, the model considers only rainfall and temperature as atmospheric drivers, although other atmospheric
factors may also influence the identification of dry and wet spells based on soil moisture
conditions.\\

Future work should extend this framework to deeper soil layers, where moisture deficits
persist longer and are more relevant to crop stress, with the aim of inferring root-zone
soil moisture from surface observations, and to multiple locations within each zone to
account for spatial variability. Incorporating additional atmospheric drivers and
time-varying copulas would further allow the framework to reflect non-stationary
conditions. More broadly, the dependency-based approach developed here provides a pathway for understanding other natural hazards, such as droughts, floods, and landslides, by characterizing their functional relationships with soil moisture and the dependencies among interconnected environmental systems.\\


\clearpage
\newpage
\bibliography{references}

\newpage
\appendix 

\section{Cross correlation of time series of variables} \label{crosscorr}
\begin{figure}[!htbp]
    \centering
    \captionsetup[subfigure]{skip=1pt}
    \begin{subfigure}{0.32\textwidth}
        \centering
        \includegraphics[width=\linewidth]{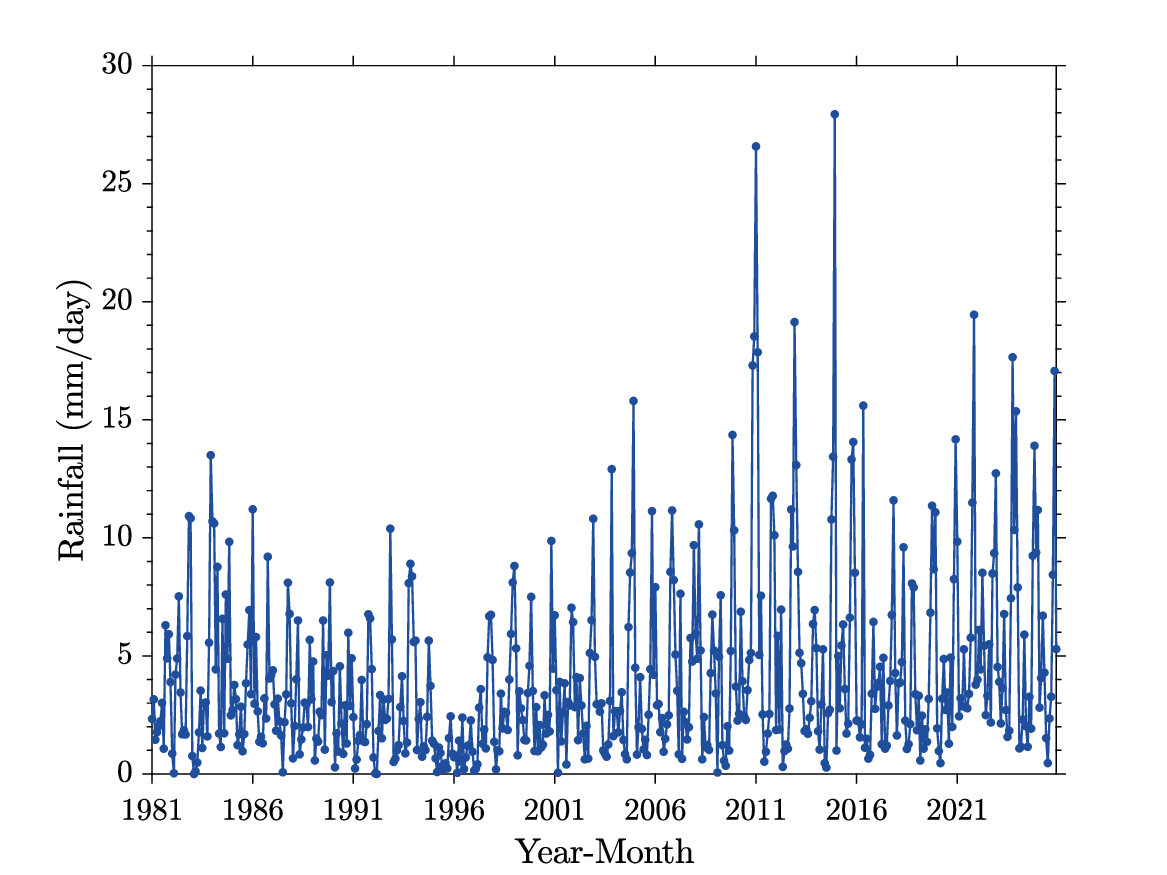}
        \label{fig:ts_a_r}
    \end{subfigure}\hfill
    \begin{subfigure}{0.32\textwidth}
        \centering
        \includegraphics[width=\linewidth]{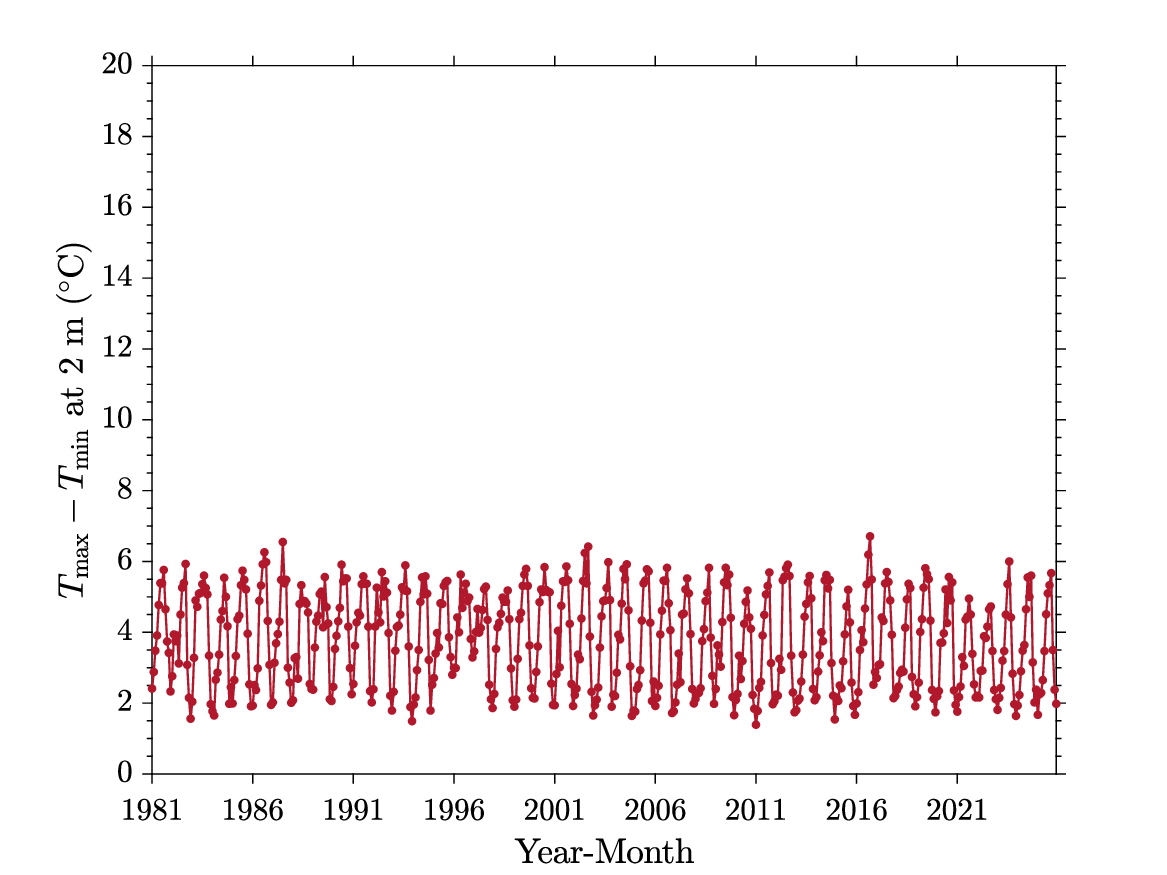}
        \label{fig:ts_a_t}
    \end{subfigure}\hfill
    \begin{subfigure}{0.32\textwidth}
        \centering
        \includegraphics[width=\linewidth]{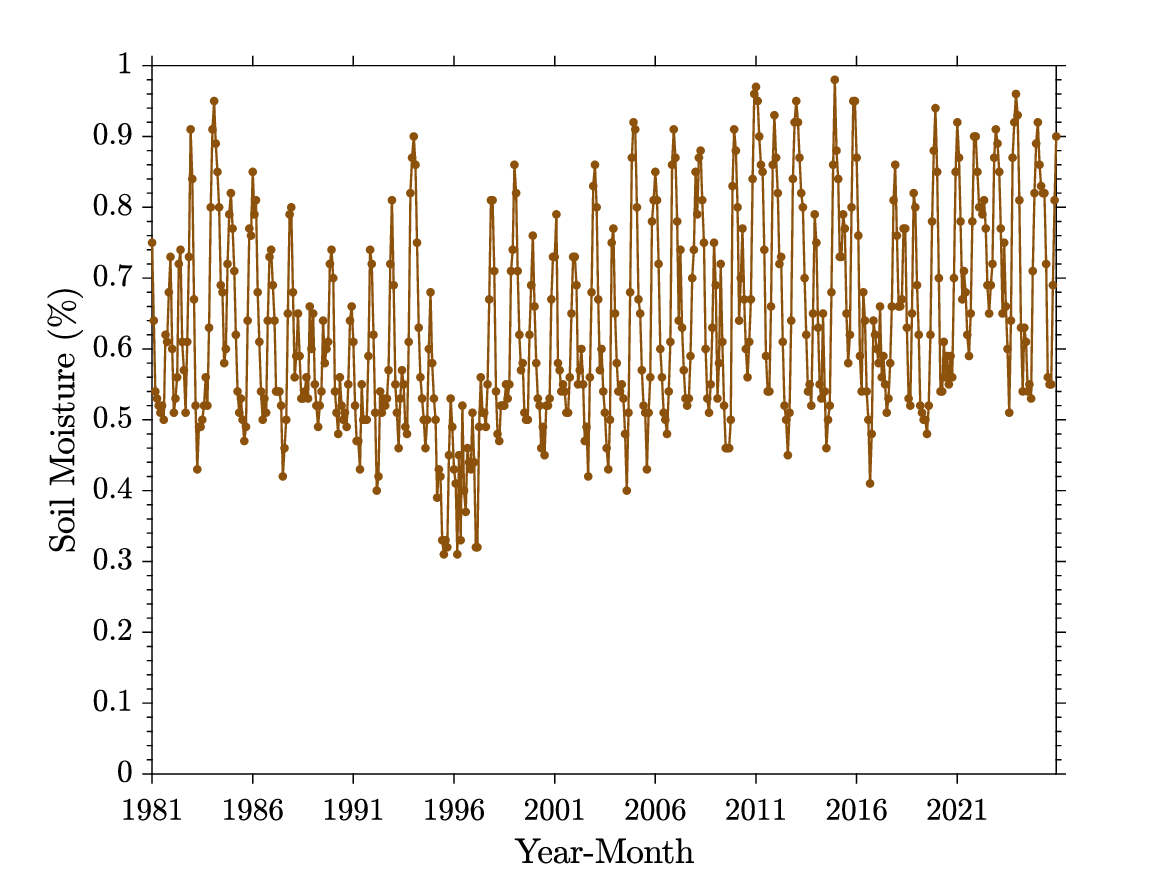}
        \label{fig:ts_a_x}
    \end{subfigure}
    \begin{subfigure}{0.32\textwidth}
        \centering
        \includegraphics[width=\linewidth]{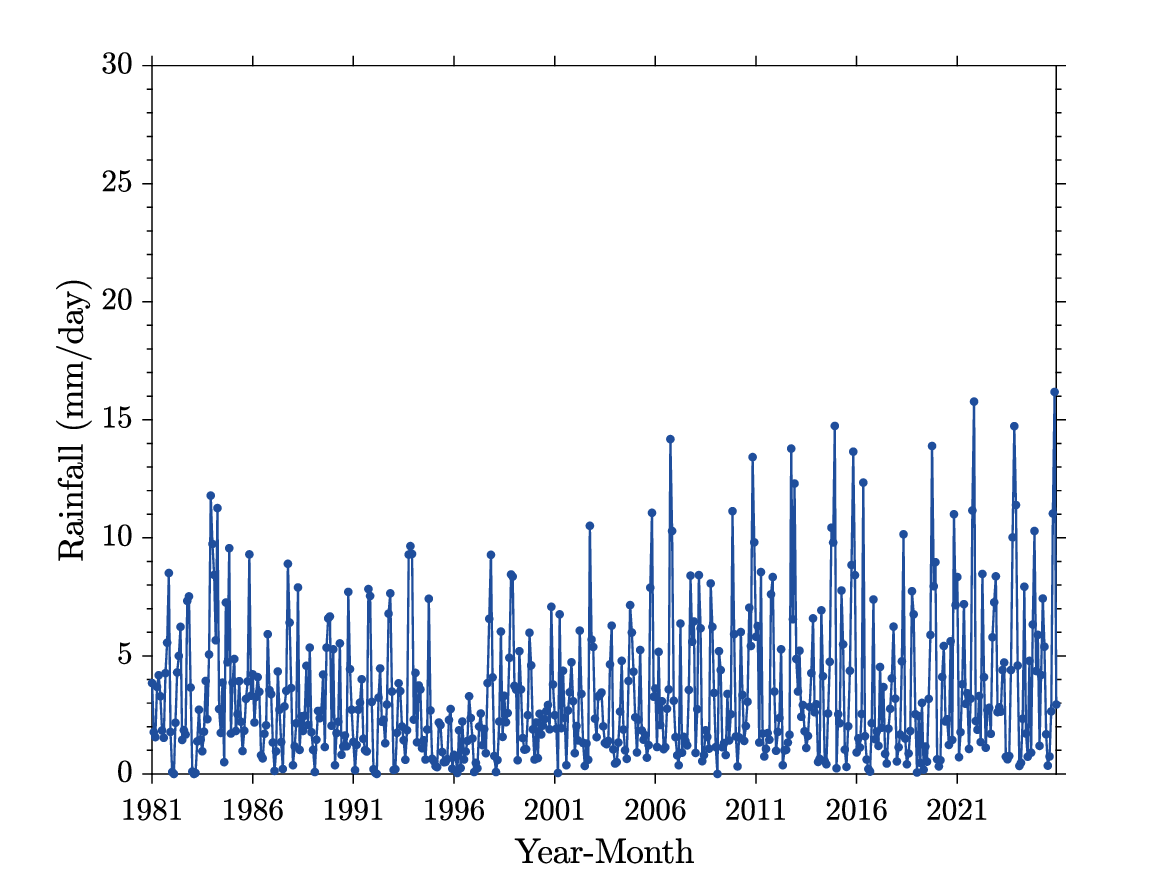}
        \label{fig:ts_k_r}
    \end{subfigure}\hfill
    \begin{subfigure}{0.32\textwidth}
        \centering
        \includegraphics[width=\linewidth]{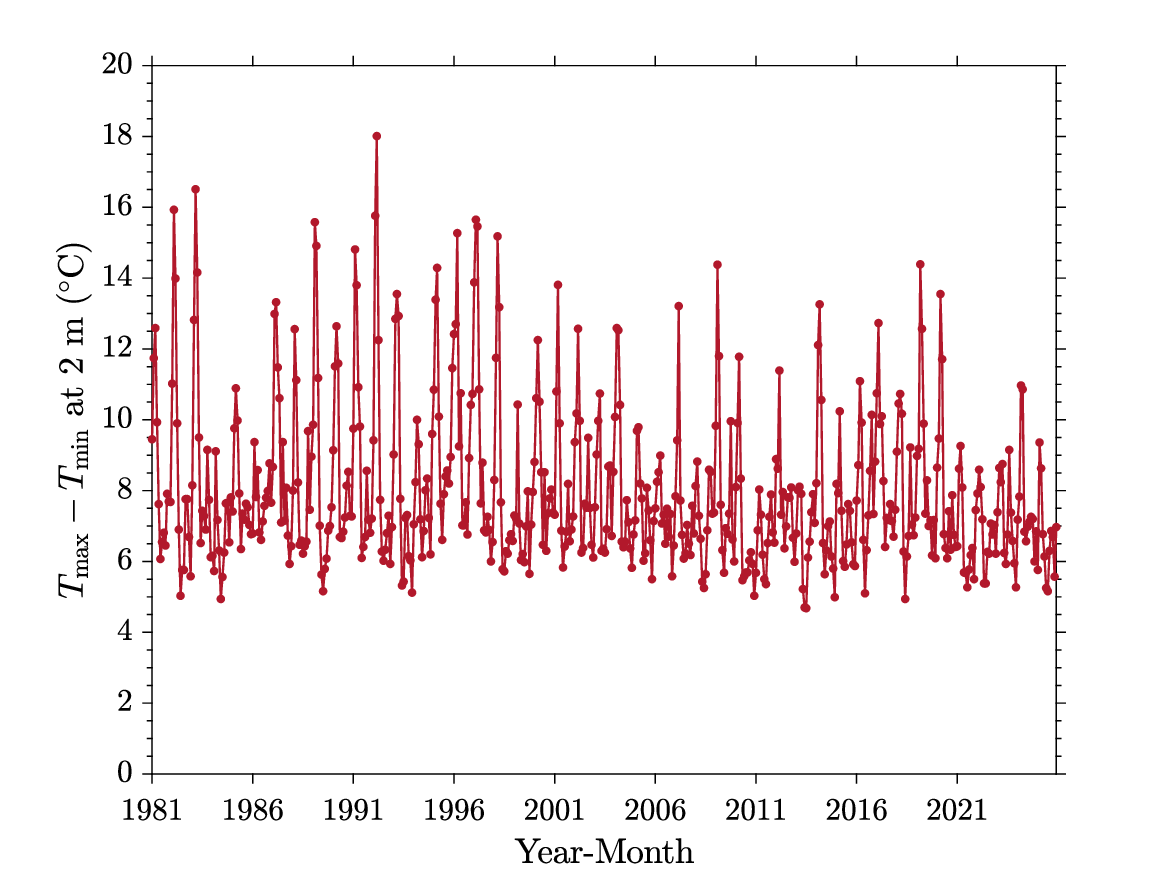}
        \label{fig:ts_k_t}
    \end{subfigure}\hfill
    \begin{subfigure}{0.32\textwidth}
        \centering
        \includegraphics[width=\linewidth]{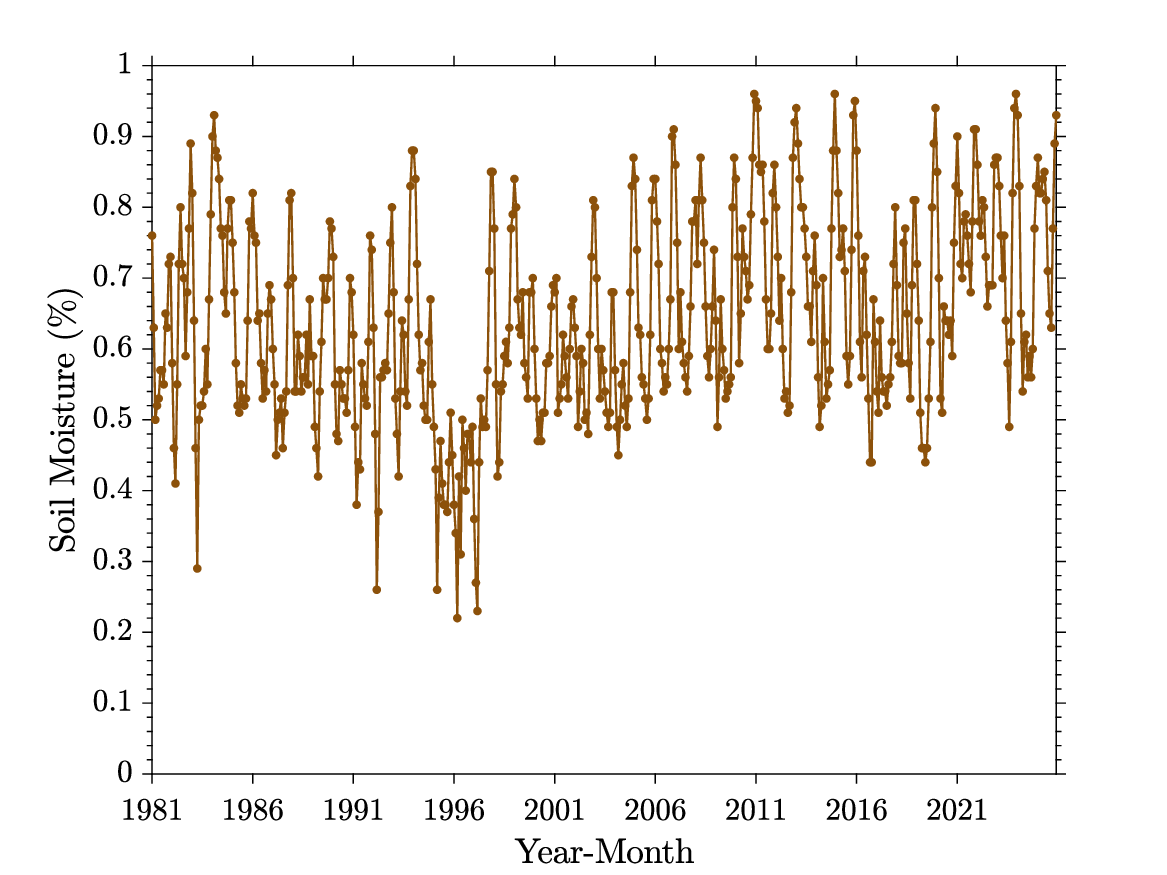}
        \label{fig:ts_k_x}
    \end{subfigure}

    \begin{subfigure}{0.32\textwidth}
        \centering
        \includegraphics[width=\linewidth]{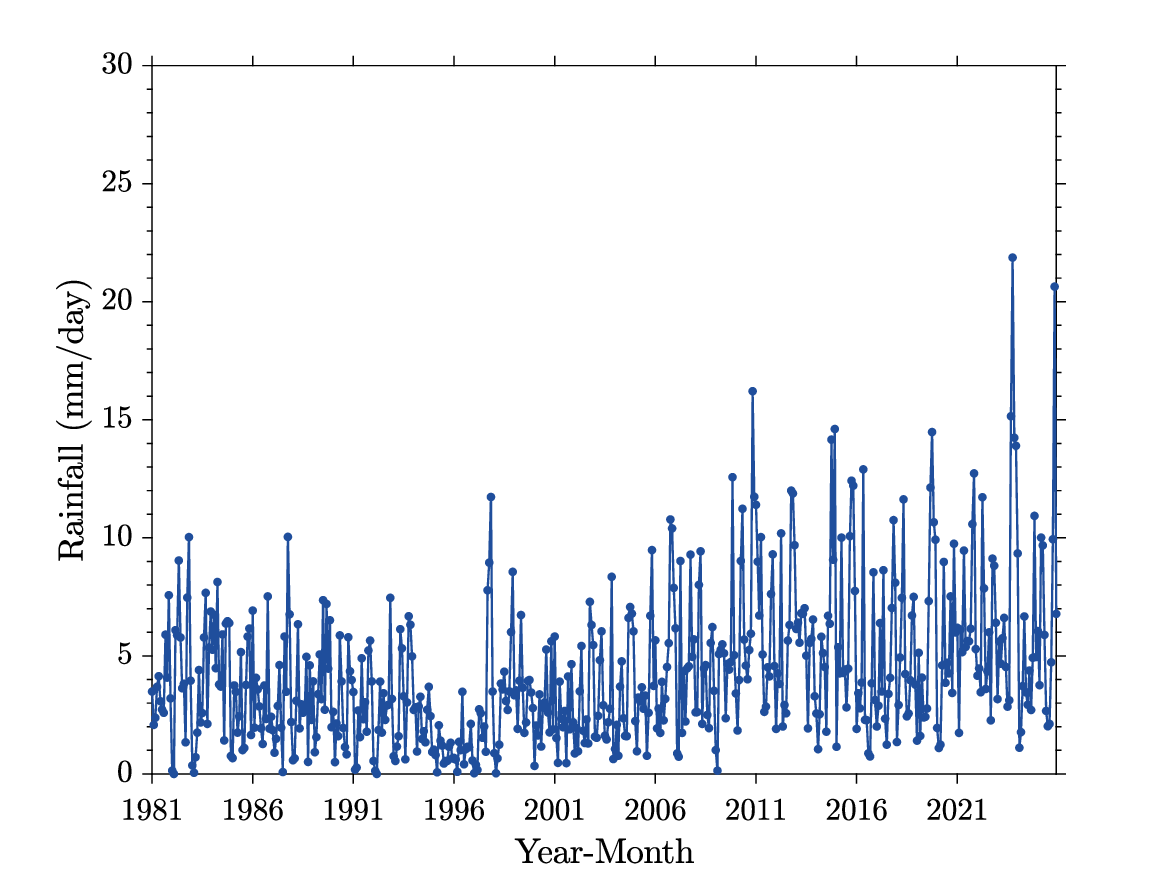}
        \label{fig:ts_r_r}
    \end{subfigure}\hfill
    \begin{subfigure}{0.32\textwidth}
        \centering
        \includegraphics[width=\linewidth]{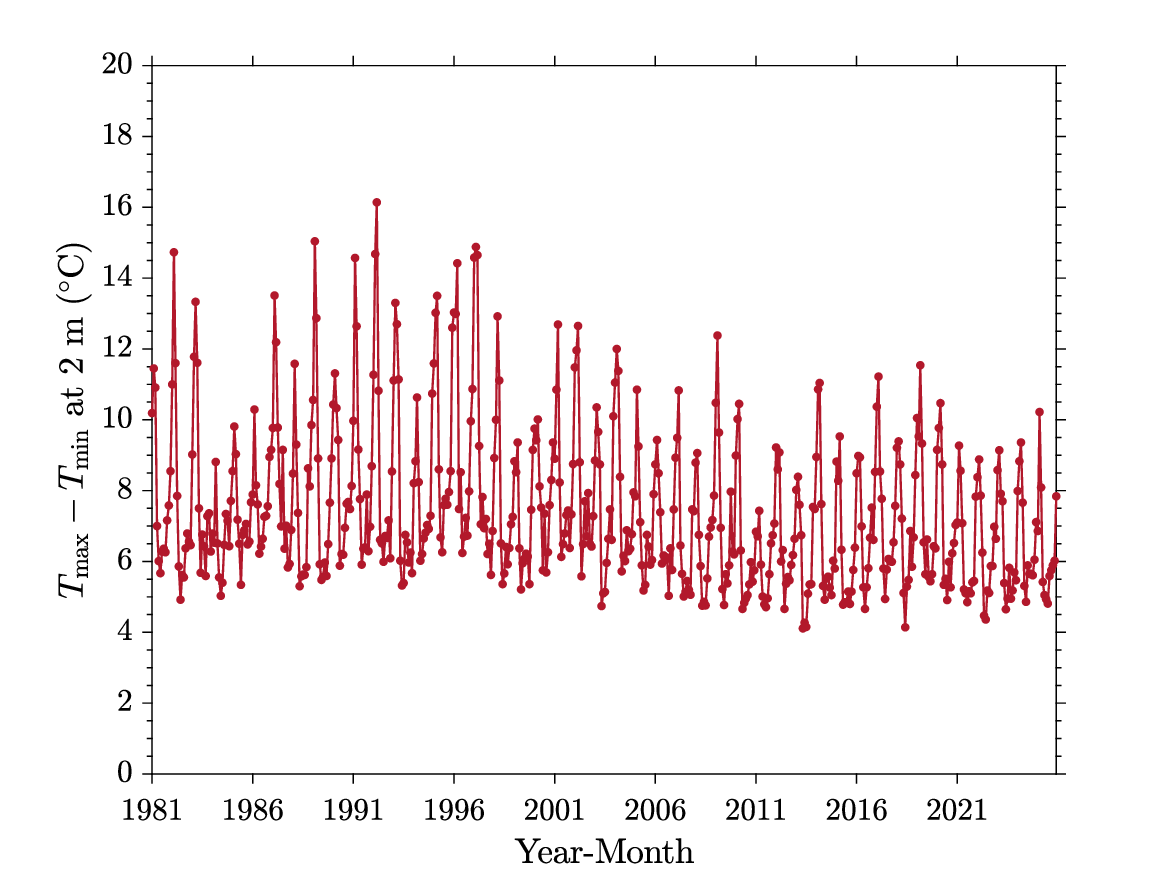}
        \label{fig:ts_r_t}
    \end{subfigure}\hfill
    \begin{subfigure}{0.32\textwidth}
        \centering
        \includegraphics[width=\linewidth]{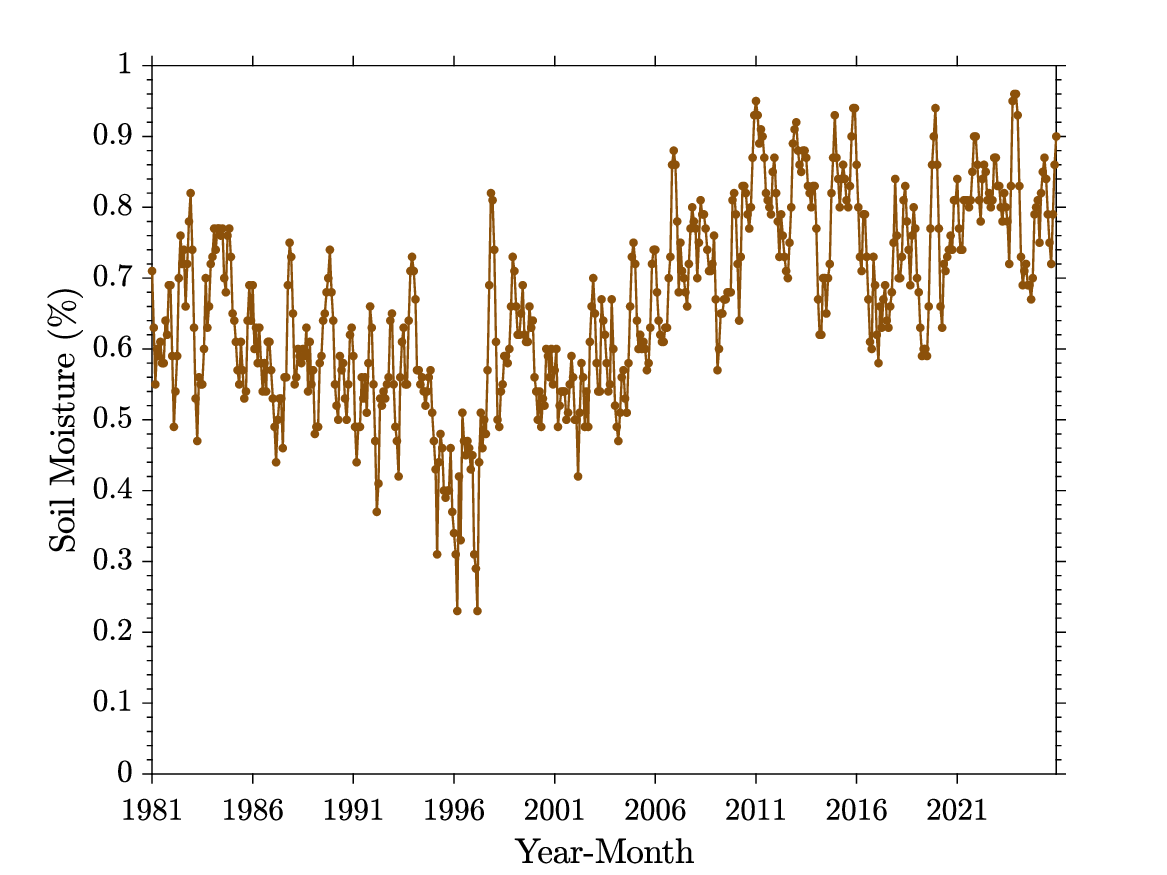}
        \label{fig:ts_r_x}
    \end{subfigure}
    \caption{Monthly time series of R, T, and X (left to right) from January 1981 to December 2025 for DZ:A, IZ:K, and WZ:R (top to bottom).}
    \label{fig:ts_all}
\end{figure}

Time series plots of the variables for each district is given in Fig. \ref{fig:ts_all}.

\begin{figure}[!htbp]
		\centering
		\begin{subfigure}{0.32\textwidth}
		\centering
		\includegraphics[width=\textwidth]{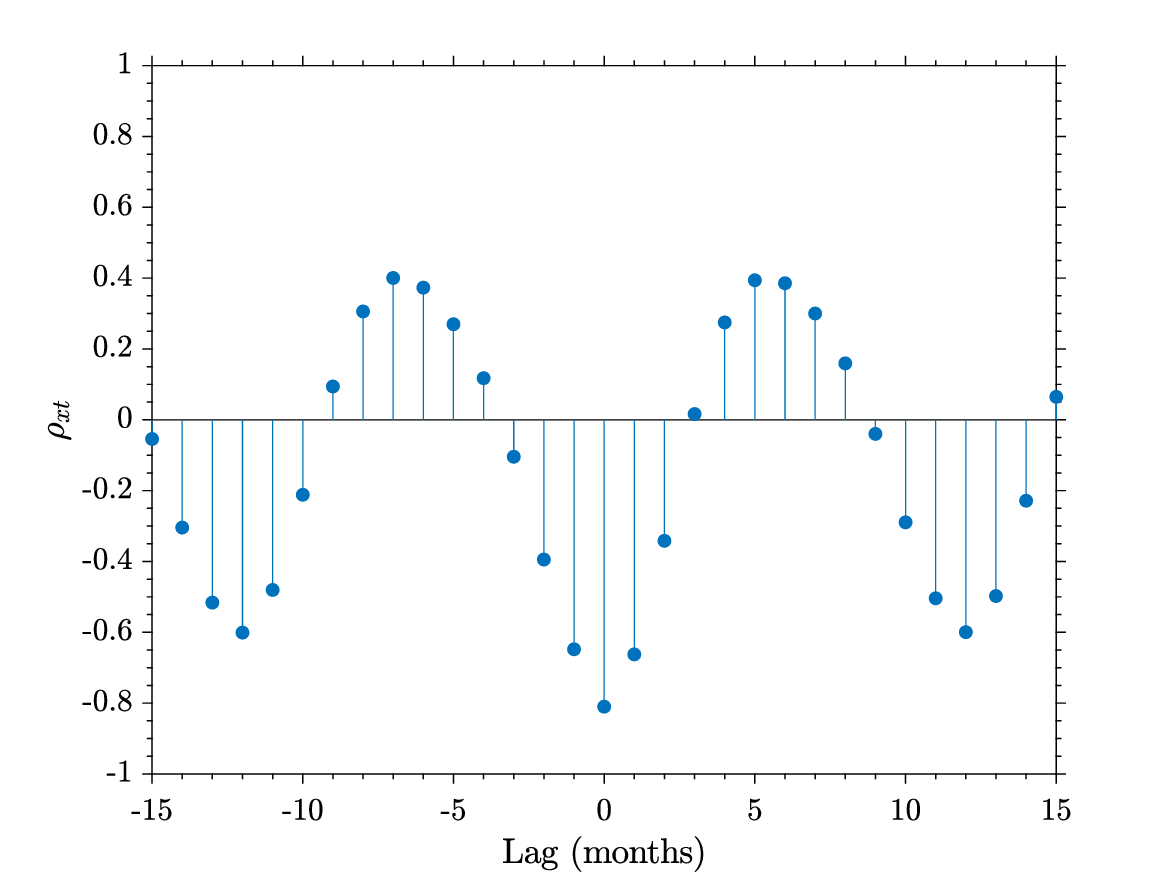}
		\end{subfigure}
		\hfill
		\begin{subfigure}{0.32\textwidth}
			\centering
			\includegraphics[width=\textwidth]{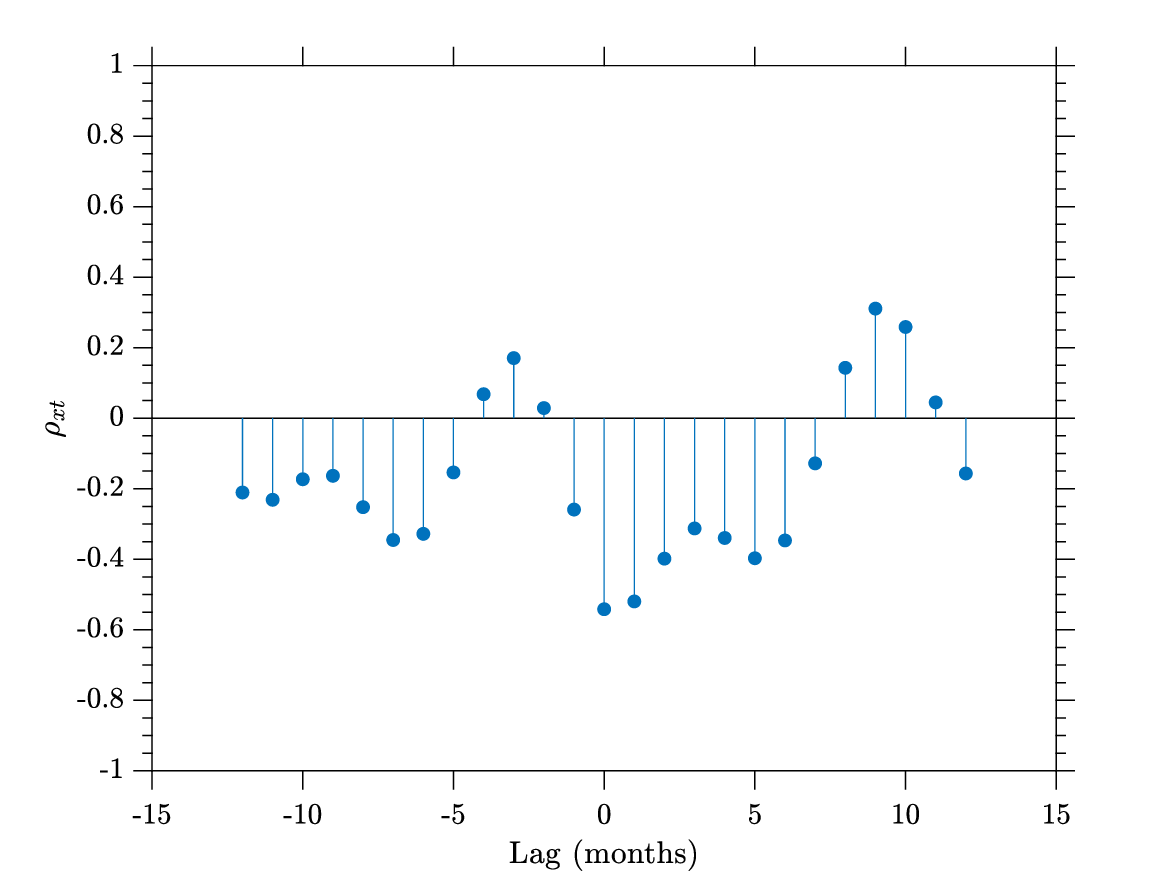}
		\end{subfigure}
		\hfill
		\begin{subfigure}{0.32\textwidth}
			\centering
			\includegraphics[width=\textwidth]{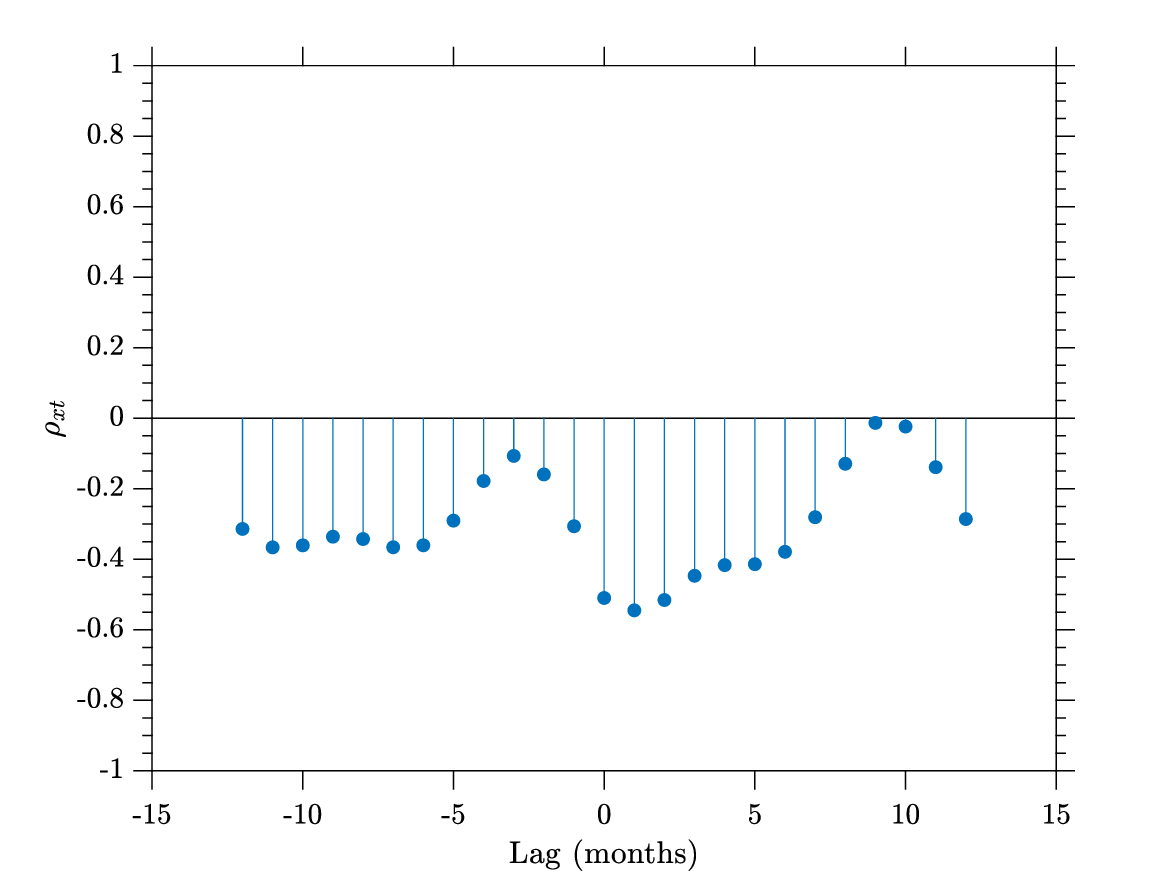}
		\end{subfigure}

		
		\begin{subfigure}{0.32\textwidth}
			\centering
			\includegraphics[width=\textwidth]{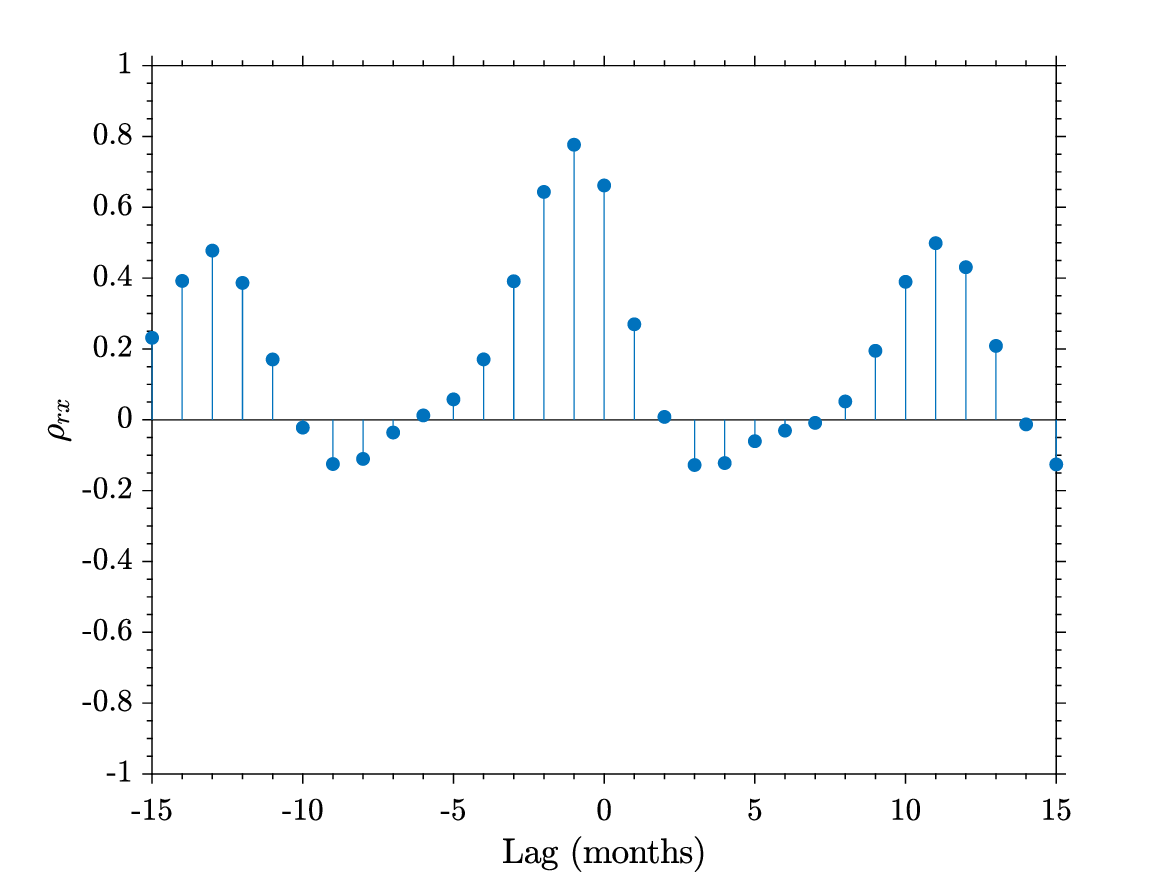}
		\end{subfigure}
		\hfill
		\begin{subfigure}{0.32\textwidth}
			\centering
			\includegraphics[width=\textwidth]{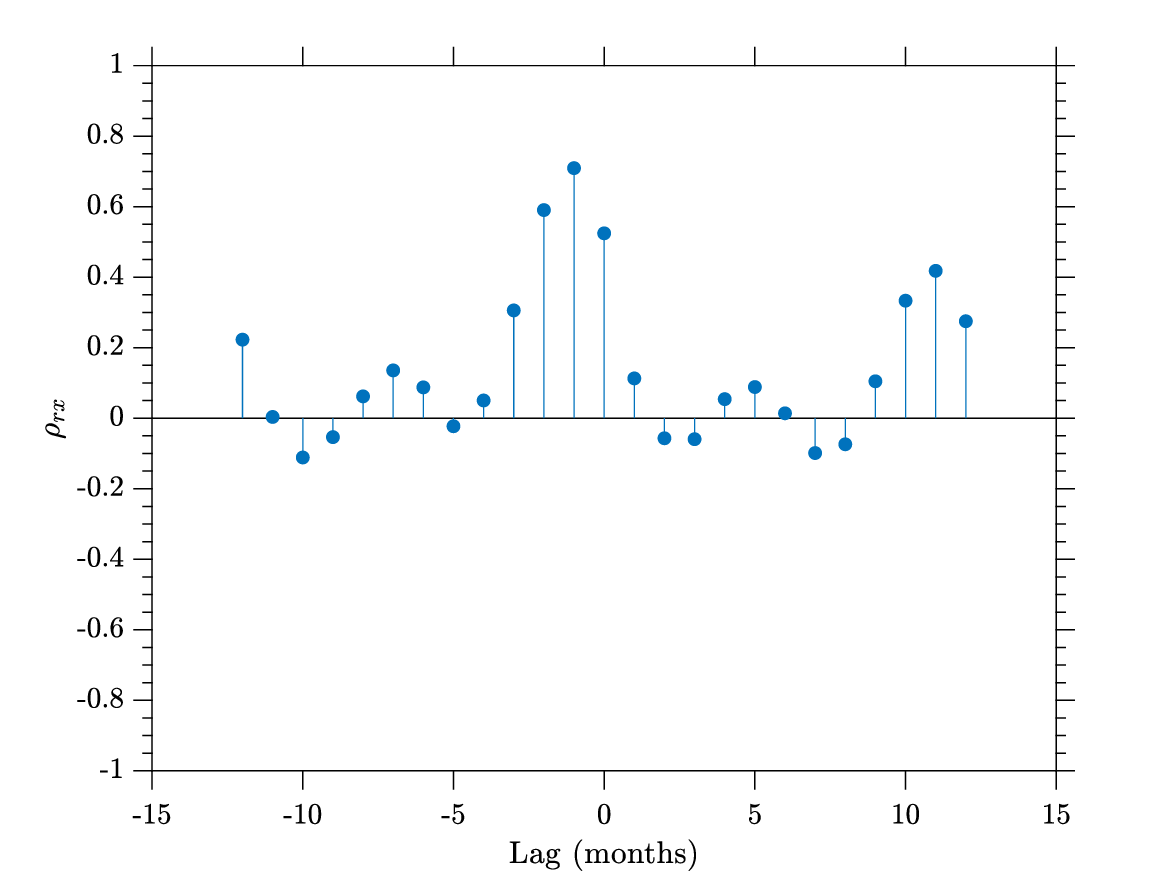}
		\end{subfigure}
		\hfill
		\begin{subfigure}{0.32\textwidth}
			\centering
			\includegraphics[width=\textwidth]{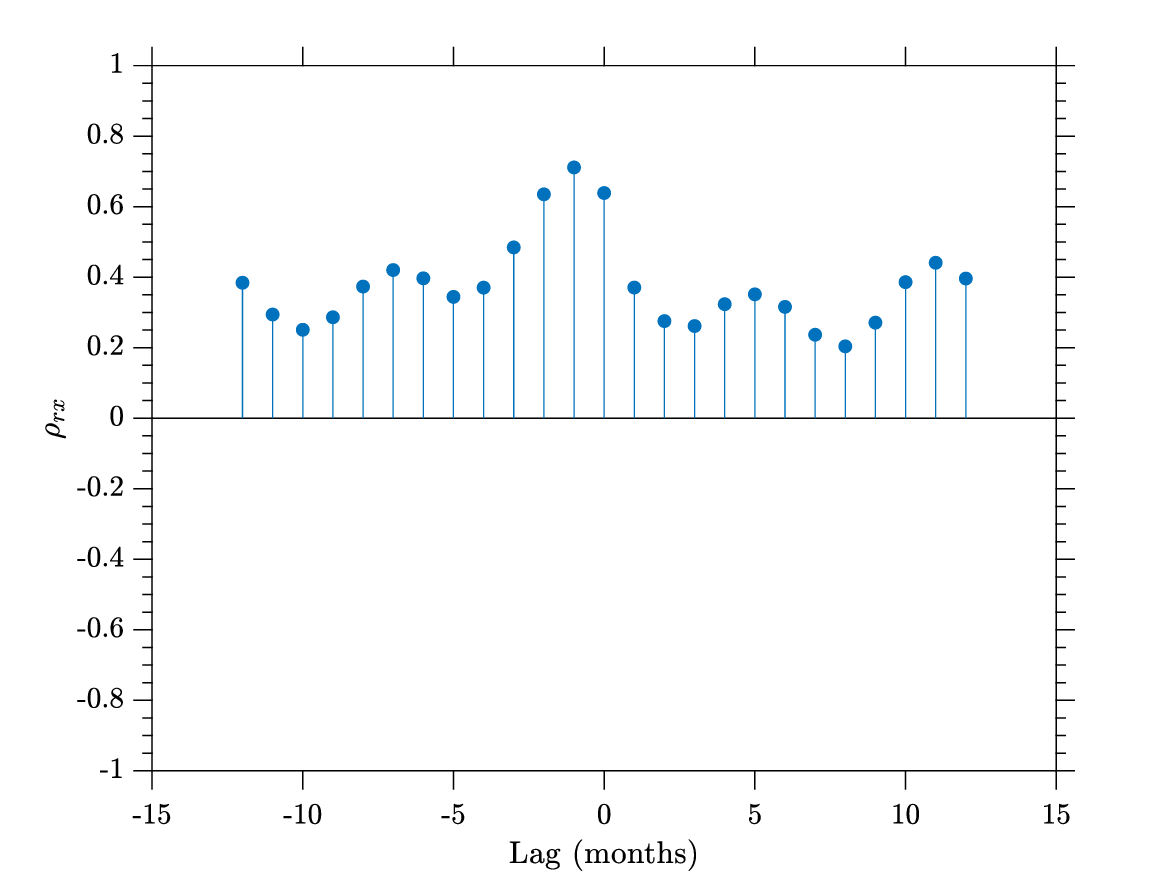}
		\end{subfigure}

		\caption{Cross-correlation plots, where the graphs from left to right correspond to the three locations DZ:A, IZ:K, and WZ:R, and they represent soil moisture $\times$ temperature (top row) and rainfall $\times$ soil moisture (bottom row). The highest cross-correlation value was negative for the soil moisture $\times$ temperature pair, whereas a positive peak cross-correlation was observed for the rainfall $\times$soil moisture pair across all three zones.}
		
		\label{fig:cross-corr}
	\end{figure}

\newpage
\noindent Cross-correlation plots between soil moisture$\times$temperature, and rainfall$\times$soil moisture are given in Fig. \ref{fig:cross-corr}. 

\newpage
\section{Properties of Conditional Copula}
\label{proof}
\begin{proposition}\label{prop:pdf}
\noindent Let the conditional cumulative distribution be
\begin{equation} \label{eq: cond copula 2}
    G(x \mid r,t) =
    \frac{\partial}{\partial F(r\mid t)}
    C_{XR\mid T}\big(F(x\mid t),F(r\mid t);
    \boldsymbol{\theta}_3\big),
\end{equation}
where $F(x\mid t)$ and $F(r\mid t)$ are defined according to eq. \eqref{eq: cond copula property}. Assuming the relevant copulas
are twice differentiable and $F(x)$ is absolutely continuous
with density $f(x)$, the conditional density of $X$ given
$R=r$ and $T=t$ is,
\begin{equation}
    g(x \mid r,t) =
    c_{XR\mid T}\big(F(x\mid t),F(r\mid t);
    \boldsymbol{\theta}_3\big)
    c_{XT}\big(F(x),F(t);\boldsymbol{\theta}_1\big)
    f(x).
    \label{23}
\end{equation}
\end{proposition}

\begin{proof}
Since $g(x\mid r,t)$ is the conditional density corresponding to
$G(x\mid r,t)$, we have
\begin{equation} \label{eq: cond cop1}
    g(x\mid r,t) = \frac{\partial}{\partial x}G(x\mid r,t).
\end{equation}
However, in the dependence structure, $x$ is conditioned on $T$. Therefore, eqs. \eqref{eq: cond copula 2}, \eqref{eq: cond cop1} yield,
\begin{align}
    g(x \mid r, t) &= \dfrac{\partial}{\partial x} \left( G(x \mid r,t) \right)\\
    &= \dfrac{\partial}{\partial x} \left( \dfrac{\partial C_{XR\mid T}\big(F(x|t),\, F(r|t);\boldsymbol{\theta}_3\big)}{\partial F(r|t)}\right)\\
    &= \dfrac{\partial^2}{\partial F(x|t)\partial F(r|t)} C_{XR\mid T}\big(F(x|t),\, F(r|t);\boldsymbol{\theta}_3\big)
      \cdot \dfrac{\partial F(x|t)}{\partial x}\\
   & = c_{XR\mid T}\big(F(x|t),\, F(r|t);\, \boldsymbol{\theta}_3\big)
      \cdot \dfrac{\partial F(x|t)}{\partial x}\\
      & = c_{XR\mid T}\big(F(x|t),\, F(r|t);\, \boldsymbol{\theta}_3\big)
      \cdot \dfrac{\partial F(x|t)}{\partial F(x)} \cdot \dfrac{\partial F(x)}{\partial x}\\
      &=c_{XR\mid T}\big(F(x|t),\, F(r|t);\, \boldsymbol{\theta}_3\big)\dfrac{\partial^2 C_{XT}\big(F(x),F(t)\big)}{\partial F(x)\,\partial F(t)} \cdot f(x)\\
      g(x \mid r, t) &=c_{XR\mid T}\big(F(x|t),\, F(r|t);\, \boldsymbol{\theta}_3\big)c_{XT}\big(F(x),F(t);\boldsymbol{\theta}_1\big)\, f(x).\label{19}
\end{align}
\end{proof}

\begin{proposition}\label{thm:proper-pdf}

\noindent The function $g(x \mid r, t)$ in eq. \eqref{19} is a proper probability density function; i.e.,
\begin{equation}
    \text{(i)}\ \ g(x \mid r, t) \ge 0
    \qquad \text{and} \qquad
    \text{(ii)}\ \ \int_{-\infty}^{\infty} g(x \mid r, t)\, dx = 1.
\end{equation}
\end{proposition}

\begin{proof}
Since copula densities are non-negative and $f(x)$ is a
non-negative marginal density, their product is also
non-negative. Therefore,
\begin{equation} \label{eq: prop2 - 1}
    g(x\mid r,t) \geq 0.
\end{equation}
Let $u=F(x\mid t)$ and $v=F(r\mid t)$, where the conditional
distributions are defined according to
eq. \eqref{eq: cond copula property}. From the chain rule,
\begin{equation}
    du = c_{XT}\big(F(x),F(t);\boldsymbol{\theta}_1\big)
    f(x)\,dx.
\end{equation}
Since $F(x\mid t)$ is a conditional CDF,
\begin{equation}
    \lim_{x\to-\infty}F(x\mid t)=0,
    \qquad
    \lim_{x\to\infty}F(x\mid t)=1.
    \label{eq31}
\end{equation}
Therefore, using the definition of the conditional copula density,
\begin{align}\label{eq: prop2 - 2}
    \int_{-\infty}^{\infty}g(x\mid r,t)\,dx
    &=\int_0^1 c_{XR\mid T}(u,v)\,du\\
    &=\frac{\partial C_{XR\mid T}(1,v)}{\partial v}
    -\frac{\partial C_{XR\mid T}(0,v)}{\partial v}=1-0=1.
\end{align}
From eqs. \eqref{eq: prop2 - 1}, \eqref{eq: prop2 - 2},
$g(x \mid r, t)$ is a proper probability density function.\\
\end{proof}

\begin{proposition}\label{thm:proper-cdf}

\noindent The function $G(x \mid r, t)$ in eq. \eqref{eq: cond copula 2} is a proper conditional cumulative distribution function in $x$; i.e.,
\begin{enumerate}
    \item[(i)] $\displaystyle\lim_{x \to -\infty} G(x \mid r, t) = 0$ and $\displaystyle\lim_{x \to \infty} G(x \mid r, t) = 1$,
    \item[(ii)] $G(x \mid r, t)$ is non-decreasing in $x$,
    \item[(iii)] $G(x \mid r, t)$ is right-continuous in $x$.
\end{enumerate}
\end{proposition}

\begin{proof}
From eqs. \eqref{eq: cond copula 2}, \eqref{eq31} and the boundary conditions of a copula,
\begin{equation} \label{eq: prop3 - 1}
\resizebox{0.95\linewidth}{!}{$\displaystyle
    \lim_{x\to-\infty} G(x\mid r,t)
    = \frac{\partial C_{XR\mid T}\big(0,\,F(r\mid t)\big)}{\partial F(r\mid t)} = 0,
    \quad
    \lim_{x\to\infty} G(x\mid r,t)
    = \frac{\partial C_{XR\mid T}\big(1,\,F(r\mid t)\big)}{\partial F(r\mid t)} = 1.
$}
\end{equation}
From eqs. \eqref{eq: cond cop1}, \eqref{eq: prop2 - 1},
\begin{equation} \label{eq: prop3 - 3}
    \frac{\partial}{\partial x}G(x\mid r,t) = g(x\mid r,t) \ge 0,
\end{equation}
and hence $G(x\mid r,t)$ is non-decreasing in $x$. Moreover, by eq. \eqref{eq: cond cop1}, $G(x\mid r,t)$ is differentiable in $x$. A differentiable function is continuous, and so $G(x\mid r,t)$ is right-continuous in $x$.
From eqs. \eqref{eq: prop3 - 1}, \eqref{eq: prop3 - 3}, $G(x \mid r, t)$ is a proper conditional cumulative distribution function.\\
\end{proof}

\clearpage
\section{Forecasts of R, T, and X}
\label{sec:sarima_forecasts}

\begin{figure}[htbp]
    \centering
    \begin{subfigure}{0.32\textwidth}
        \centering
        \includegraphics[width=\linewidth,height=3.2cm]{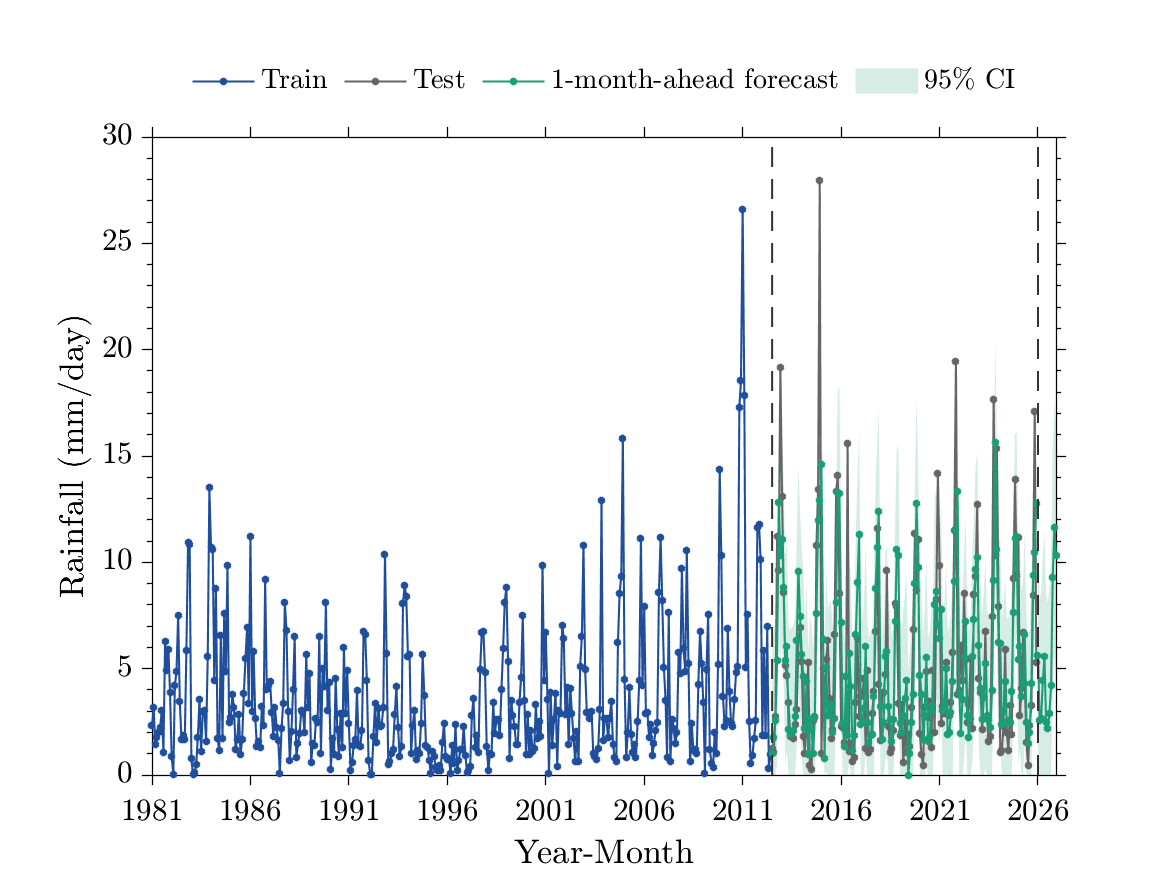}
        \caption{}
        \label{fig:fc_a_R}
    \end{subfigure}
    \hfill
    \begin{subfigure}{0.32\textwidth}
        \centering
        \includegraphics[width=\linewidth,height=3.2cm]{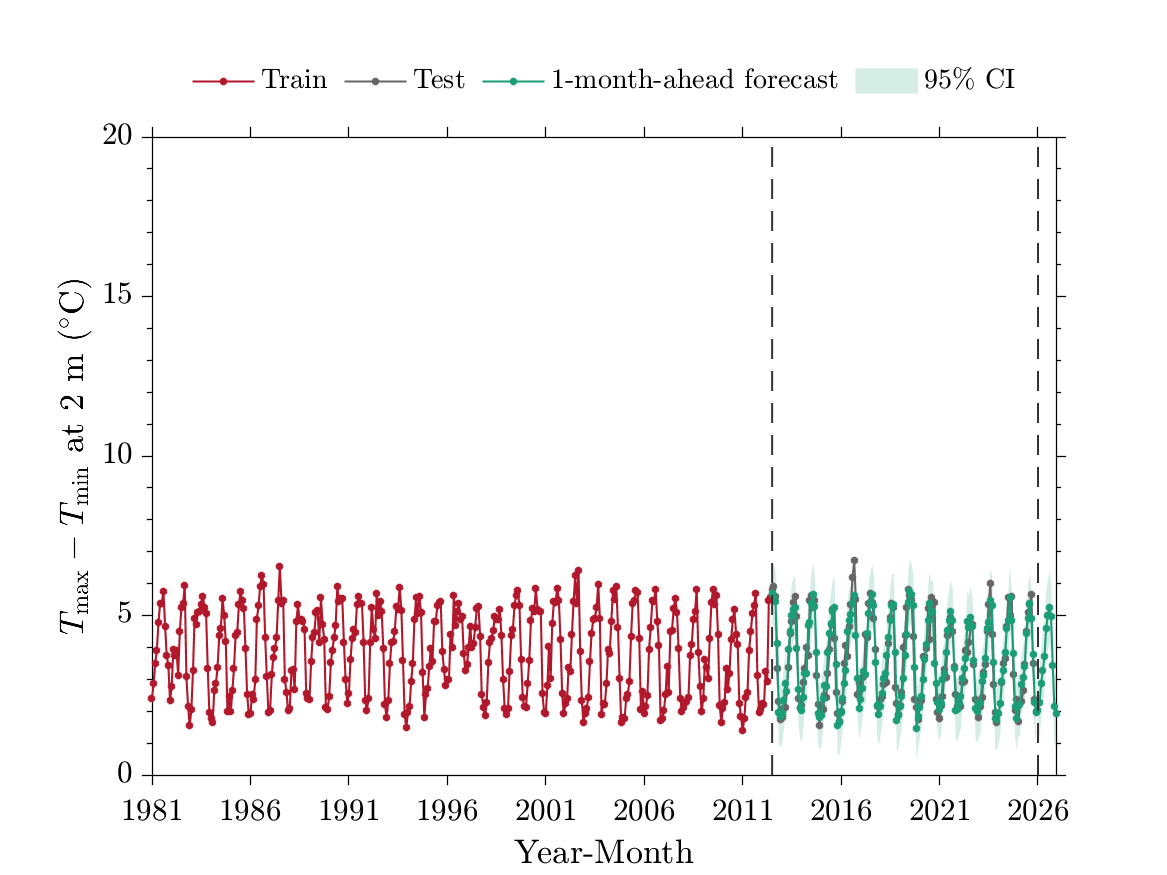}
        \caption{}
        \label{fig:fc_a_T}
    \end{subfigure}
    \hfill
    \begin{subfigure}{0.32\textwidth}
        \centering
        \includegraphics[width=\linewidth,height=3.2cm]{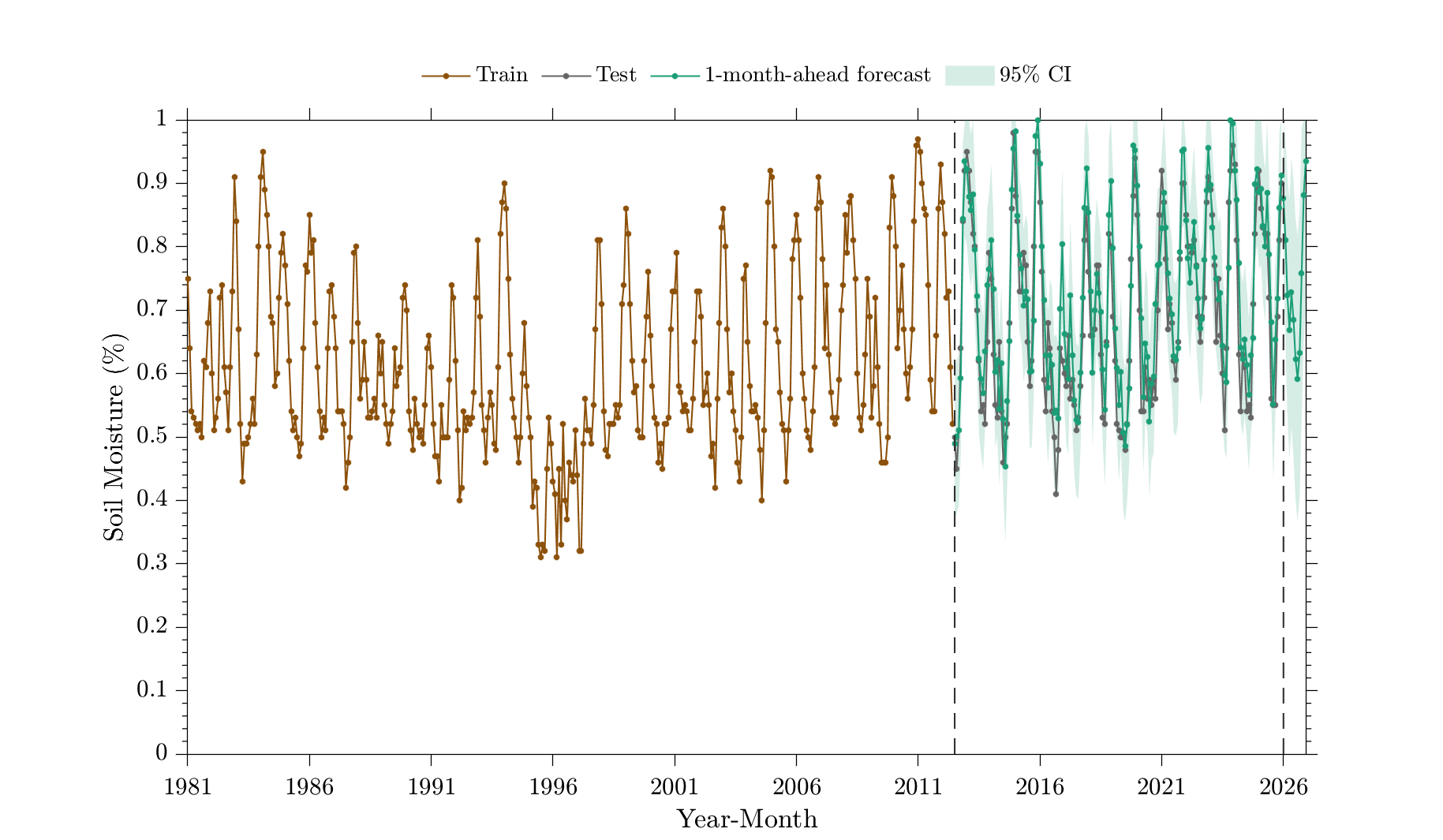}
        \caption{}
        \label{fig:fc_a_X}
    \end{subfigure}

    \vspace{0.3cm}

    \begin{subfigure}{0.32\textwidth}
        \centering
        \includegraphics[width=\linewidth,height=3.2cm]{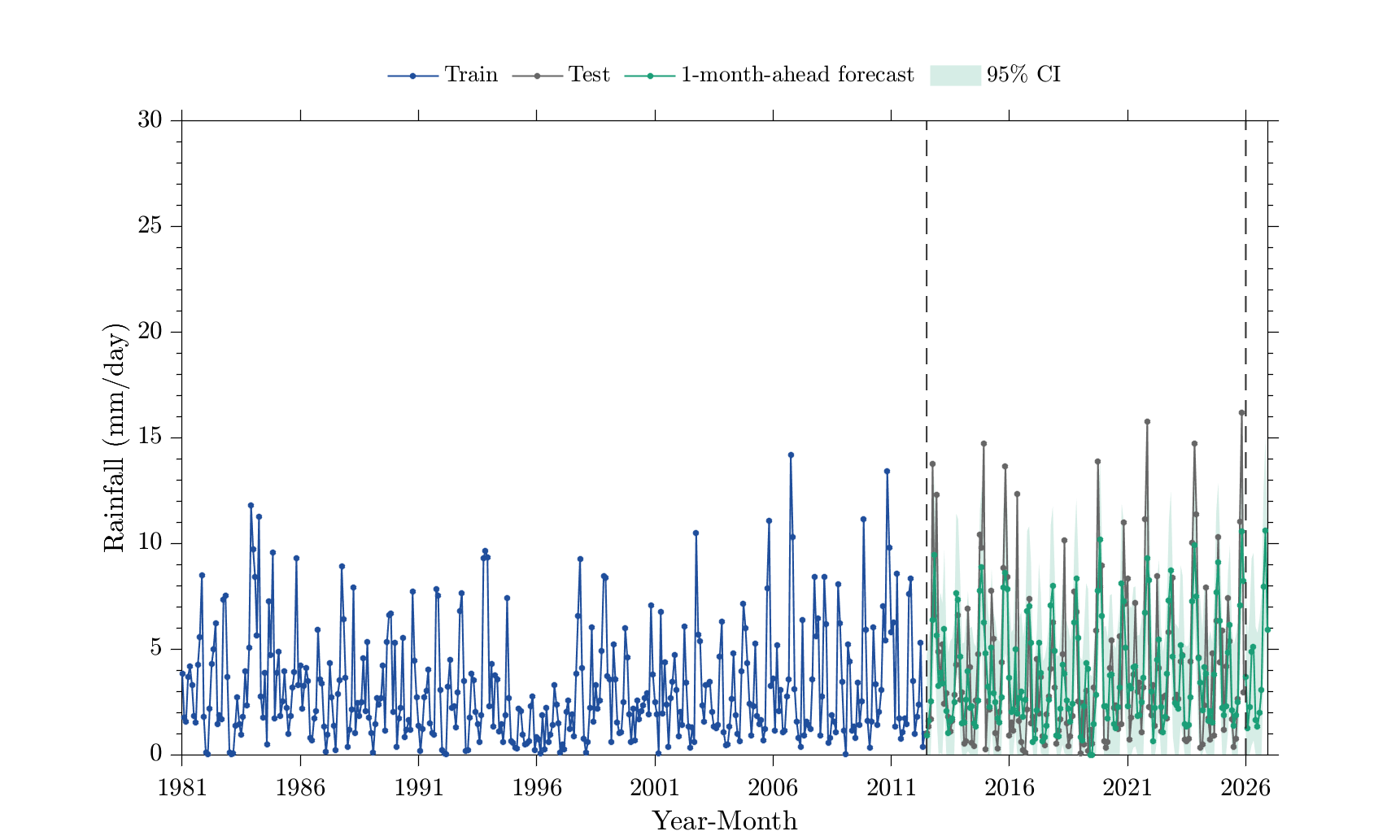}
        \caption{}
        \label{fig:fc_k_R}
    \end{subfigure}
    \hfill
    \begin{subfigure}{0.32\textwidth}
        \centering
        \includegraphics[width=\linewidth,height=3.2cm]{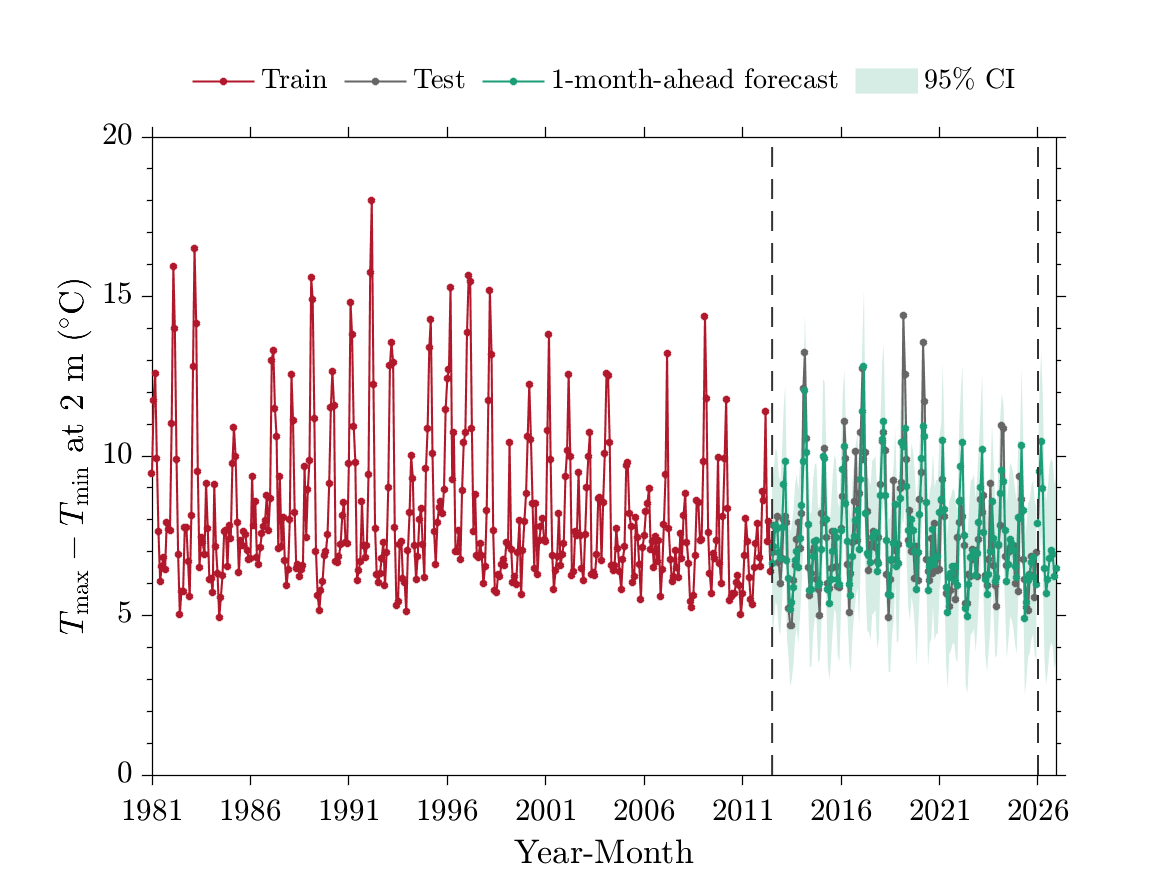}
        \caption{}
        \label{fig:fc_k_T}
    \end{subfigure}
    \hfill
    \begin{subfigure}{0.32\textwidth}
        \centering
        \includegraphics[width=\linewidth,height=3.2cm]{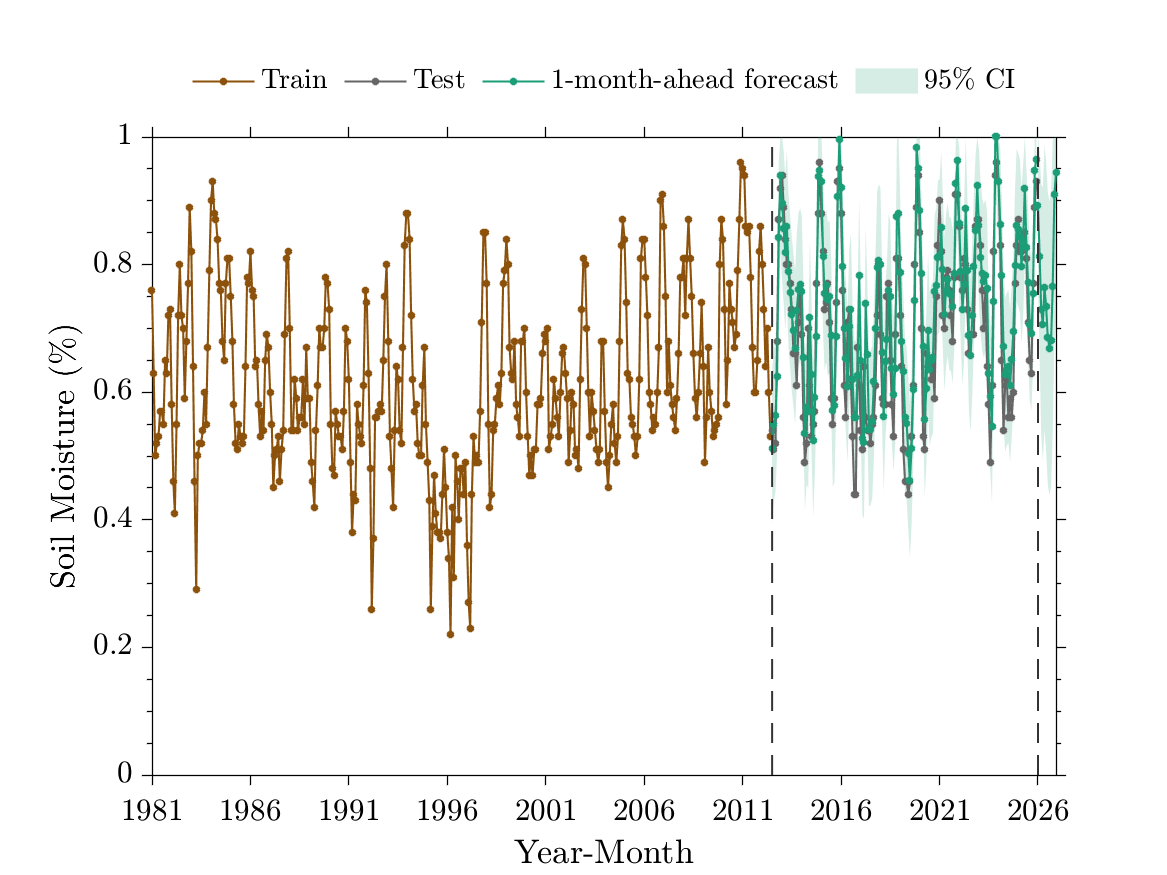}
        \caption{}
        \label{fig:fc_k_X}
    \end{subfigure}

    \vspace{0.3cm}

    \begin{subfigure}{0.32\textwidth}
        \centering
        \includegraphics[width=\linewidth,height=3.2cm]{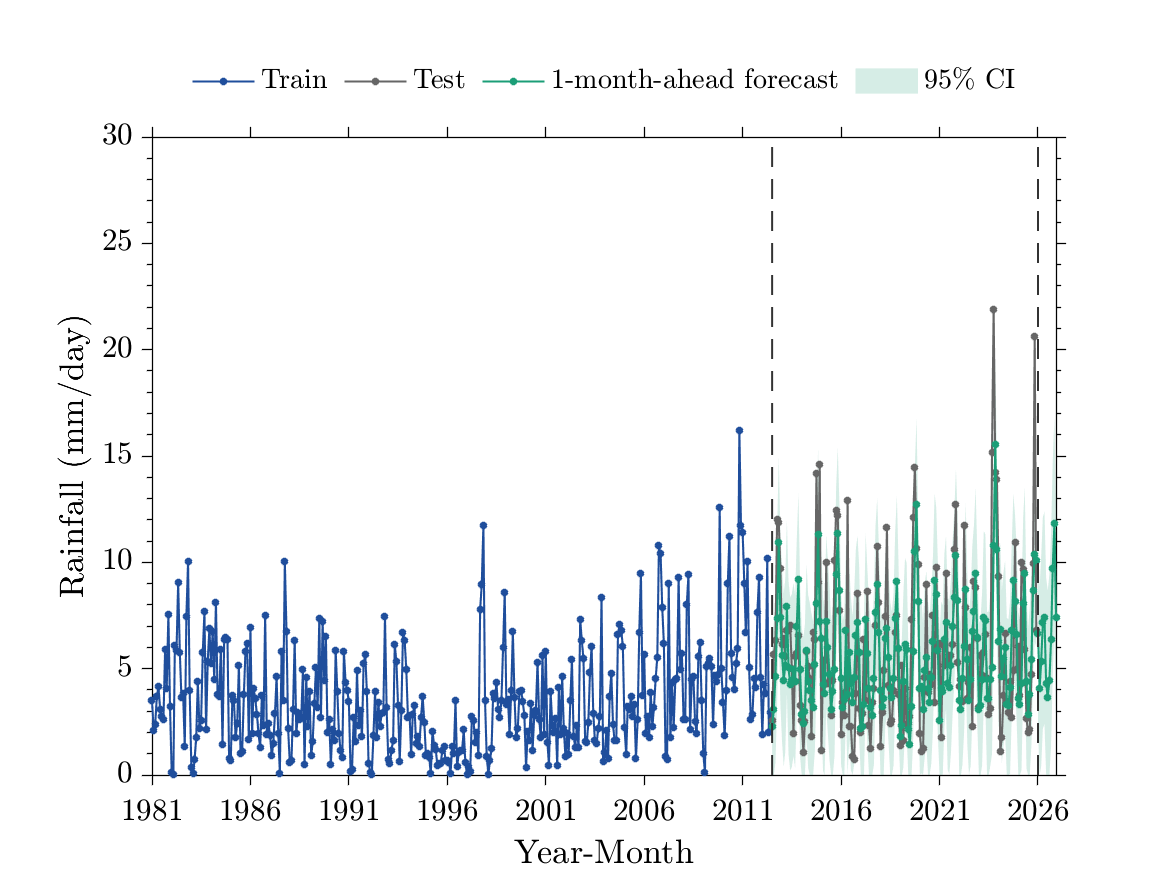}
        \caption{}
        \label{fig:fc_r_R}
    \end{subfigure}
    \hfill
    \begin{subfigure}{0.32\textwidth}
        \centering
        \includegraphics[width=\linewidth,height=3.2cm]{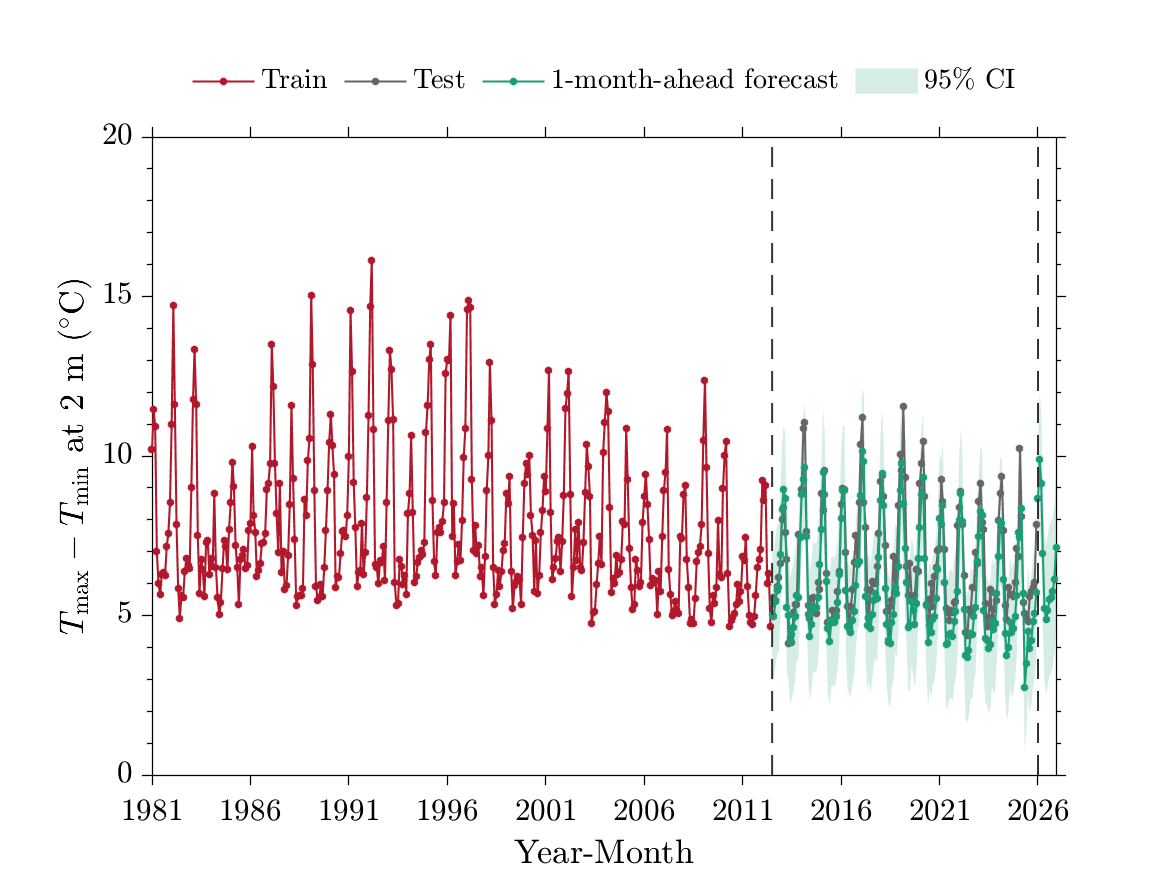}
        \caption{}
        \label{fig:fc_r_T}
    \end{subfigure}
    \hfill
    \begin{subfigure}{0.32\textwidth}
        \centering
        \includegraphics[width=\linewidth,height=3.2cm]{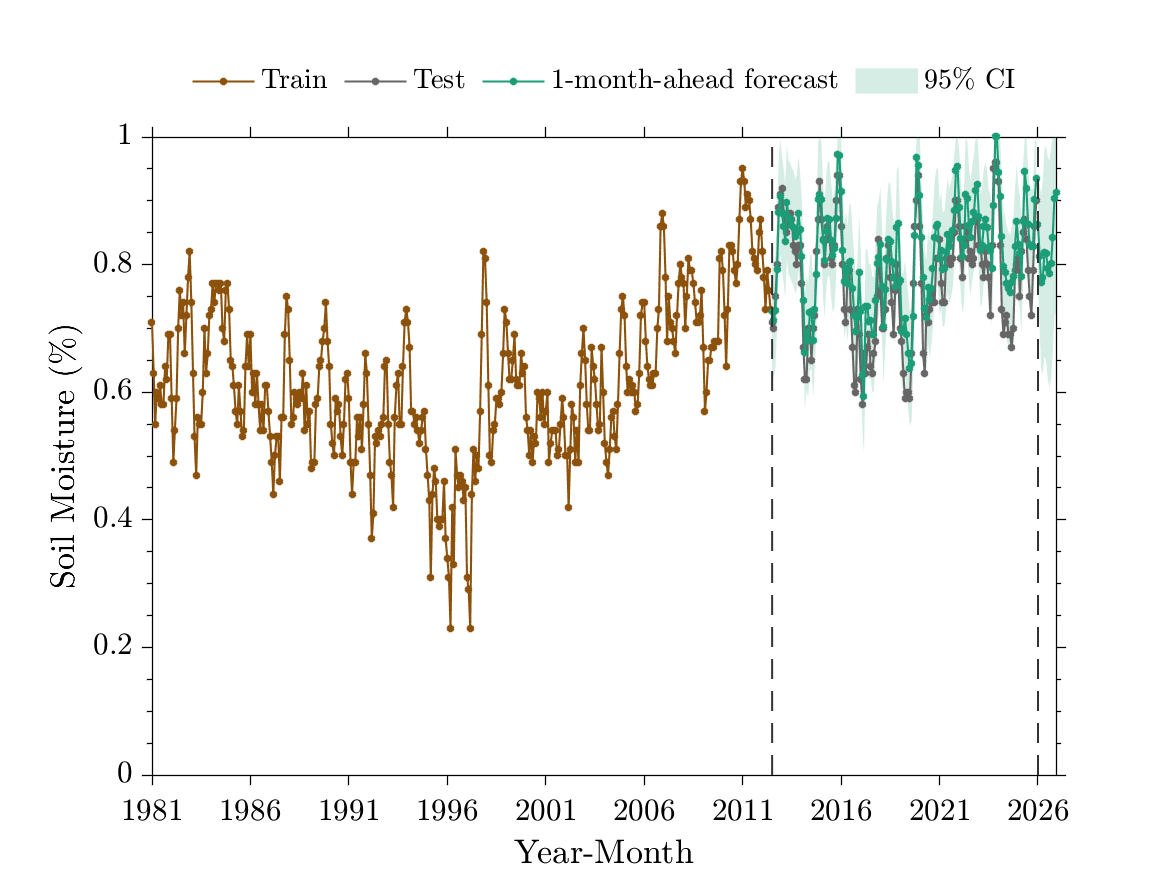}
        \caption{}
        \label{fig:fc_r_X}
    \end{subfigure}

    \caption{Forecasts of $R$, $T$, and $X$ (left to right) for DZ:A, IZ:K, and WZ:R (top to bottom) for 2026 (Jan--Dec), shown with the observed series. The shaded band marks the 95\% confidence interval.}
    \label{fig:fc_all}
\end{figure}

\end{document}